\documentclass[twocolumn]{aastex701}
\usepackage{amsmath}
\usepackage{xcolor}
\hypersetup{allcolors=black}

\shorttitle{Roman LMC constraints on primordial black holes}
\shortauthors{Rubin and Szapudi}

\begin{document}

\title{Carpe Diem! 28 Hours of Roman Observations of the Large Magellanic Cloud: Eight Microlensing Candidates and Dark Matter Constraints}

\newcommand{\uhawaii}{\affiliation{Department of Physics and Astronomy, University of Hawai`i at M{\=a}noa, Honolulu, HI 96822, USA}}
\newcommand{\lbnl}{\affiliation{E.O. Lawrence Berkeley National Laboratory, 1 Cyclotron Rd., Berkeley, CA 94720, USA}}
\newcommand{\ifahawaii}{\affiliation{Institute for Astronomy, University of Hawai`i at M{\=a}noa, Honolulu, HI 96822, USA}}

\author[0000-0001-5402-4647]{David Rubin}
\uhawaii
\ifahawaii
\lbnl
\email{drubin@hawaii.edu}
\author[orcid=0000-0003-2274-0301]{Istv\'an Szapudi}
\ifahawaii
\email{istvan@hawaii.edu}

\begin{abstract}
Primordial black holes (PBHs) that contribute to dark matter
can be detected through gravitational microlensing when they
temporarily brighten a background star. The Nancy Grace Roman
Space Telescope observed the Large Magellanic Cloud (LMC) at a
two-minute cadence for 6.9 and 21.2 hours in November 2026.
October images extend the baseline for most stars. We fit all
accepted images of each star within a visit simultaneously,
allowing the stellar flux and sky to vary while modeling
persistent light from neighboring sources (``scene-modeling''
photometry). We obtain and search 1.81 million F146 light
curves. Eight events favor a finite-source lens over simple
stellar-variability models. The highest-ranked source may be
a foreground brown dwarf. We estimate detection efficiency
by injecting events into the light curves. If we set aside
the possible foreground source and attribute the other seven
events to PBHs of mass $M=1.35\times10^{-9}\,M_\odot$, where
our sensitivity is greatest, we estimate $f\simeq1.8\%$ for
the PBH fraction of Galactic halo dark matter. However, the
observed duration and amplification distributions are in
tension with those expected for PBHs of this mass with
standard halo kinematics. Possible explanations include
previously unrecognized stellar variability, different lens
velocities, or extended lenses with angular sizes
comparable to those of the source stars. If none of the
candidates is due to PBHs, our tightest one-sided 95\% upper
limit is $f<0.76\%$ at the same mass, the strongest constraint
in this mass range.
\end{abstract}


\section{Introduction}\label{sec:intro}

When a foreground compact object passes close to the line of sight to a distant star, its gravity deflects the star's light. The result is an amplification of the flux that peaks at the closest approach.
For a point source and a lens moving at constant relative velocity, the light curve is symmetric about this maximum \citep{paczynski,Griest1991MicrolensingLimits}.

Primordial black holes \citep[PBHs, e.g.,][]{Carr1975PBHMassSpectrum,carrkuhnel2020} are one possibility for dark matter and microlensing provides a sensitive probe of much of their possible mass range. If PBHs make up a fraction $f$ of the Milky Way dark matter, the expected number of microlensing events at a given PBH mass scales linearly with $f$. The dense stellar fields of the Large Magellanic Cloud (LMC) provide millions of sightlines through the Galactic halo \citep{paczynski,macho,ogle}. At fixed geometry and transverse speed, the Einstein crossing time scales as the square root of lens mass. High-cadence monitoring of the Magellanic Clouds with OGLE has constrained $f$ to less than 1\% down to $1.4\times10^{-8}\,M_\odot$ \citep{shortogle}.

Reaching lower masses requires both rapid sampling and sensitivity to small flux changes. As the Einstein angle shrinks below the angular radius of a star, averaging the magnification over the stellar disk suppresses the peak. Observations of M31 with Subaru Hyper Suprime-Cam (HSC) probe this regime \citep{niikura2019,Smyth2020}. The HSC results illustrate how the inferred PBH abundance depends on the interpretation of individual events. \citet{sugiyama2026} reported 12 microlensing candidates, but \citet{mrozHSC} identified all 12 as variable stars in an independent analysis of the same data.

During commissioning, the Nancy Grace Roman Space Telescope monitored the LMC for 6.9 and then 21.2 hr at a two-minute cadence. The large field of view and high sensitivity make this a particularly interesting dataset for microlensing. Roman resolves individual stars in this crowded field, allowing us to measure their baseline fluxes and thus estimate their angular sizes to better interpret any events. 

This work is organized as follows. We describe the Roman observations and photometry in Section~\ref{sec:data} and the microlensing search in Section~\ref{sec:search}. Section~\ref{sec:observed} presents the candidate light curves and discusses the source properties. We measure the detection efficiency with simulated events in Section~\ref{sec:halo} and use it to constrain the PBH fraction $f$ in Section~\ref{sec:rate}. Section~\ref{sec:conclusions} summarizes our findings.

\section{Observations and photometry}\label{sec:data}

We construct F146 light curves by measuring individual exposures and using that photometry to calibrate each detector image onto the same scale. After this, we fit the images of each star jointly (a ``scene model'') within each November visit to produce the final light curves for microlensing searches.

\subsection{Observations and Source Catalog}

We search two November 2026 visits to the LMC for microlensing (Table~\ref{tab:visits}). Together they provide 28.09 hr of monitoring at roughly two-minute cadence across all 18 Wide Field Instrument (WFI) detectors. An additional extremely brief October visit extends the full time span to 37.47 days. We thus use it to constrain stellar variability and the baseline flux, but search for peaks only in November. We use the 579 exposures in the longest November 29--30 sequence, excluding 69 isolated or sparsely grouped exposures. In October we omit the first exposure after each filter change or pointing shift greater than $10''$ to allow the telescope to settle.

\begin{table}[!ht]
\centering
\caption{Roman F146 observations of the LMC}\label{tab:visits}
\footnotesize
\setlength{\tabcolsep}{1.3pt}
\renewcommand{\arraystretch}{1.12}
\begin{tabular*}{\columnwidth}{@{\extracolsep{\fill}}lrrr@{}}
\hline
Visit (2026) & Oct 24 & Nov 17 & Nov 29--30 \\
\hline
Program & 1008 & 1018 & 1018 \\
CAR & 140 & 166.0 & 166.1 \\
Use & Baseline & Search & Search \\
\noalign{\smallskip}
Exposures used & 15 & 216 & 579 \\
Integration (s) & 60.087 & 66.412 & 66.412 \\
First MJD & 61337.383183 & 61361.676390 & 61373.974532 \\
Last MJD & 61337.401433 & 61361.963209 & 61374.858103 \\
Span (hr) & 0.438 & 6.884 & 21.206 \\
Median cadence (s) & 75.739 & 113.676 & 116.876 \\
Largest gap (s) & 208.846 & 123.042 & 597.174 \\
\hline
\end{tabular*}
\end{table}

The first November 29 F146 exposure supplies a Level 4 reference catalog of 1,862,349 sources. We search only sources in this catalog (although we do include 15,890 whose only usable November photometry comes from November 17) and we search for possible events that peak in either November visit. We identify each source by detector and catalog label. We obtain reliable F087$-$F158 colors for 1,615,220 sources by matching the Roman catalogs from programs 1006 and 1008. We use these colors to model the point-spread function (PSF) and estimate stellar radii. For stars without reliable colors we use the mean training color for photometry and infer radii from stars of similar F146 magnitude (Section~\ref{sec:events}).

\subsection{Photometry of individual exposures}

\begin{figure}[!tbp]
\centering
\includegraphics[width=\linewidth]{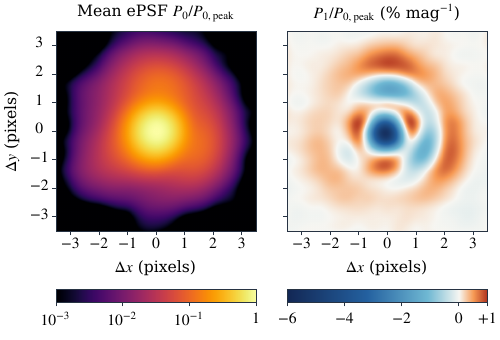}
\caption{F146 ePSF on WFI14 for November 29--30. Left, $P_0$ at the mean training color $c_0=-0.21$ mag on a logarithmic scale from $10^{-3}$ to 1 after normalization to its peak. Right, $P_1$ on a linear scale in percent of the same peak per magnitude of F087$-$F158. For redder stars, the response decreases in blue regions and increases in orange regions and the effect is quite large (several percent per unit color at the peak of the ePSF).}
\label{fig:epsf}
\end{figure}

Roman's detectors are used to sample up the ramp, reading out nondestructively and accumulating charge as the image is taken; combinations of reads are known as ``resultants.'' Sudden jumps in flux are flagged as cosmic rays. Roman was in commissioning at the time of these observations, so the pointing stability and cosmic-ray detection had not been completely tuned. Thus, some pixels on the gradients of stellar PSFs were rejected as cosmic rays some of the time. To weight all resultants equally, we measure stellar fluxes on calibrated Level 2 images using $\mathtt{DATA}+\mathtt{DUMO}$ (Difference Uniform Minus Optimal) (see the \href{https://roman-docs.stsci.edu/data-handbook/wfi-data-levels-and-products}{Roman Data Handbook}). We retain the pipeline linearity and flat-field corrections and reject pixels with any quality flag other than \texttt{WARM}, including \texttt{JUMP\_DET}.

The broad F146 passband makes the effective PSF (ePSF, \citealt{Anderson2000}) sensitive to stellar color. For each detector and November visit, we use isolated stars to fit the ePSF (Figure~\ref{fig:epsf})
\begin{equation}\label{eq:epsf}
P(\boldsymbol{x},c)=P_0(\boldsymbol{x})+(c-c_0)P_1(\boldsymbol{x}),
\end{equation}
where $c$ is the F087$-$F158 color and $c_0$ is the mean training color. We clip $c$ at the 1st and 99th percentiles of the training sample. We use the November 17 profiles for October.

We fit each star at its catalog position and estimate the local sky from surrounding pixels. These initial measurements let us reject unreliable exposures and determine the spatial calibration. We weight pixels by the inverse variance predicted from the model flux. In each $7\times7$ stamp we require a usable central pixel, at least 30 good pixels, and more than 65\% of the sum of squared ePSF values on good pixels. We reject measurements within 7.5 pixels of a pixel flagged \texttt{GW\_AFFECTED\_DATA} or less than eight pixels from a detector edge.

\subsection{Spatial calibration within each November visit}

We calibrate each November detector image with an ensemble of reference stars. We select isolated Roman Level 4 stars from the ePSF training sample ($19\leq {\rm F146}<21$) with usable photometry in at least 60\% of that detector's exposures during the visit. We normalize each image by the median of the reference stars' flux ratios relative to their visit medians. After correcting the overall response, we fit a smooth spatial correction with a Gaussian width of 512 pixels using a broader sample of isolated stars with stable fluxes. In both visits, the overall response correction and the spatial correction each change the fluxes by less than $0.1\%$ rms. We apply no temporal detrending to individual stars.

\subsection{Simultaneous photometry within each visit}

We fit each star's accepted images jointly within each November visit to separate variability from persistent light in the field. Checks on registration, reference-star coverage and photometric scatter retain 2,602 of 3,888 detector images on November 17 and 10,260 of 10,422 on November 29--30. On November 17, 1,230 images failed only because at most 65\% of the reference stars had usable photometry. Masking pixels flagged for jumps reduced coverage but improved the recovery of simulated events.

We represent the persistent light of the star and its surroundings by a shared image $S$ on a half-pixel grid. For pixel $i$ in exposure $t$, at position $\boldsymbol{x}_{it}$ relative to the star, we model the calibrated, sky-subtracted signal as
\begin{equation}
D_{it}=S(\boldsymbol{x}_{it})+d_t P(\boldsymbol{x}_{it},c)+b_t+\epsilon_{it},
\label{eq:scene}
\end{equation}
where $P$ is the ePSF from Equation~\ref{eq:epsf}, $d_t$ is the change in stellar flux relative to the visit median, $b_t$ is the residual sky level, and $\epsilon_{it}$ is the pixel noise. We fit $d_t$ and $b_t$ separately for each exposure and downweight discrepant pixels. The shared image accounts for neighboring light even as the pixel mask changes.

Related methods have been used for supernovae \citep{knop2003,holtzman2008}, lensed quasars \citep{tewes2013} and individual microlensing targets \citep{calchinovati2015}. To our knowledge, this is the first application of simultaneous, pixelized scene-modeling photometry to a large-scale search for stellar microlensing events.

To recover the flux level in each visit, we fit the target ePSF to the shared image, including its predictions for masked pixels. Where November 29--30 data are available, we fit cataloged neighbors in that image and apply the same additive correction to all visits. We fit one baseline flux per light curve. Unresolved neighbors can still bias the inferred amplification.

\subsection{Combining visits and measuring precision}

We use nearby reference stars to place the earlier visits on the November 29--30 flux scale while preserving changes in individual stars between visits. To account for uneven ice coverage on November 17, we fit a local flux scale. This reduces the scatter on withheld stars (median across detectors) from 2.08\% to 1.05\%. Although the exposure-to-exposure corrections within each visit are small, matching the photometry between visits is more challenging. Among 4,619 well-sampled test stars, the median absolute difference between visits is 1.23\%.

For each November flux $F_i$, we increase the formal uncertainty $\sigma_i$ as needed to account for excess scatter in successive flux differences and in the full visit. For October we include a calibration uncertainty shared by exposures at the same pointing. The final sample contains 1,811,804 stars with November photometry, of which 1,569,104 also have October measurements.

To characterize the photometric precision on timescales relevant to microlensing, we compute median fluxes in 30 min bins for the stars used in our injection tests (Section~\ref{sec:halo}). The median fractional scatter across stars, measured as 1.4826 times the median absolute deviation, is 0.48\% on November 17 and 0.45\% on November 29--30. We use the original, unbinned photometry for the microlensing search and all light-curve fits.

\begin{table*}[!t]
\centering
\caption{Cumulative counts for the joint search by peak visit.}\label{tab:steps}
\small
\begin{tabular}{lrrr}
\hline
Step & Nov 17 & Nov 29--30 & Efficiency Simulations \\
\hline
Light curves searched & 1,294,220 & 1,795,914 & 1,299,456 \\
Template score $\geq7$ & 5,458 & 27,715 & 797,759 \\
Usable fit & 4,025 & 26,696 & 791,050 \\
1. Trimmed gain $\geq50$ & 2,018 & 17,651 & 735,110 \\
2. Two-sided baseline & 405 & 5,286 & 470,546 \\
3. Residual score $<6$ & 35 & 1,310 & 343,020 \\
4. $\Delta Q_{\rm Harm}>0$ & 5 & 14 & 319,933 \\
5. $\Delta Q_{\rm Flare}>0$ & 2 & 6 & 293,987 \\
\hline
\end{tabular}
\par\smallskip\begin{minipage}{.88\textwidth}\footnotesize
The first row counts a star in each visit with usable photometry. Subsequent rows assign a star to the visit with the higher trigger score. October contributes only to the fits and residuals. Simulations count primary disk trials over all 47 masses before weighting. The peak-time match is applied after the last row.
\end{minipage}
\end{table*}

\section{Search for microlensing events}\label{sec:search}

We search the November light curves for isolated peaks and use all visits to distinguish microlensing from stellar variability.

\subsection{Point-Lens Model}
We fit a uniform stellar disk magnified by a single point lens and use a robust loss to compare the lens and variability models.

We assign all the baseline light $B$ to one star and fit a single baseline across all available visits. For a point lens with a rectilinear trajectory we write
\begin{align}
 u^2(t)&=u_0^2+[(t-t_0)/t_{\rm E}]^2,\\
 A(u)&=(u^2+2)/(u\sqrt{u^2+4}).
\end{align}
Here $t_0$ is the time of closest approach, $u_0$ the minimum separation in angular Einstein radii $\theta_{\rm E}$, and $t_{\rm E}$ the time to move by one Einstein radius.

We neglect limb darkening, which is generally weaker in the near infrared than in the optical \citep[see][Figure~4]{Neilson2011}. To account for the finite angular size of the star, we average the point-source amplification over a uniformly bright disk of radius $\rho=\theta_\star/\theta_{\rm E}$,
\begin{equation}
 A_{\rm d}(\boldsymbol u,\rho)=\frac{1}{\pi\rho^2}
 \int_{|\boldsymbol s|\leq\rho}
 A(|\boldsymbol u-\boldsymbol s|)\,d^2\boldsymbol s .
\end{equation}
We integrate analytically along rays from the lens and numerically over angle. The predicted flux is $B A_{\rm d}$. We use $w$ for the full width at half maximum (FWHM) of the excess above $B$.

We measure how well each model $M$ fits the same data using the Huber loss \citep{huber1964robust}
\begin{equation}
 Q_M=\sum_i q[(F_i-M_i)/\sigma_i],\quad
 q(z)=\begin{cases}z^2 & |z|\leq3,\\
 6|z|-9 & |z|>3.\end{cases}
\end{equation}
Smaller $Q$ means a better fit. Residuals up to $3\sigma_i$ contribute as in $\chi^2$. Beyond that, the penalty grows only linearly, so an outlier has less influence. We use differences in $Q$ to compare fits. 

\subsection{Trigger and five selection criteria}
We use a matched filter to find the strongest brightening per star. Only promising peaks proceed to a full lens fit and five tests (Table~\ref{tab:steps}).

We compare each light curve with model peaks (templates) in each November visit with data. We test 3,439 templates on November 17 and 11,618 on November 29--30. Trial peaks lie at least 0.45 hr from the visit boundaries. We use 17 logarithmically spaced widths from 6 min to 7 hr and three shapes, $(\rho,u_0)=(3,3)$, $(4,0)$ and $(12,0)$.

We measure each deviation from the visit median $\widetilde F$ in units of its uncertainty and clip it at $\pm8$. For a template $h_i$ with unit peak excess, the trigger score $S$ is
\begin{align}
 z_i &= \operatorname{clip}\!\left(\frac{F_i-\widetilde F}{\sigma_i},-8,8\right),\\
 S &= \frac{\sum_i (z_i-\bar z)(h_i-\bar h)}
 {\sqrt{\max\!\left[1.5,\sum_i(h_i-\bar h)^2\right]}} .
\end{align}
We subtract the means to remove constant offsets. All sums and means use valid data from that visit alone.

We keep the highest score across both visits and require $S\geq7$. With clipping and a minimum denominator of $\sqrt{1.5}$, a single spike on a flat light curve scores at most $8/\sqrt{1.5}\simeq6.53$. For a fixed, well-sampled template in independent Gaussian noise, $S$ approximates the signal-to-noise ratio; however searching thousands of templates means that $S=7$ is not a $7\sigma$ detection.

For the 33,173 triggers, we fit the template height and a constant baseline using all visits, including October. We discard 2,452 fits with a nonpositive height or baseline.

For the remaining 30,721 stars, we minimize $Q_{\rm Lens}$ over $B,t_0,t_{\rm E},u_0^2$ and $\rho$ using the exposure midpoints. We require the peak to fall within the triggering November visit and impose $0.015\leq t_{\rm E}/{\rm hr}\leq30$, $0\leq u_0\leq30$ and $\rho\leq20$.

\emph{1. Multiple exposures must support the peak.} We set aside the two measurements that most favor lensing over constant flux. Let $d_i$ be the contribution of exposure $i$ to $Q_{\rm constant}-Q_{\rm Lens}$, and $d_{(1)}$ and $d_{(2)}$ the two largest contributions. For $N$ measurements we require
\begin{equation}
 \frac{\sum_i d_i-d_{(1)}-d_{(2)}}{\max(1,Q_{\rm Lens}/N)}
 \geq 50 .
\end{equation}
This trimmed gain penalizes poor fits without refitting. The test reduces sensitivity to one- or two-exposure events.

\emph{2. November data must bracket the peak.} We require a November measurement before $t_0-1.5w$ and another after $t_0+1.5w$. The two visits may supply opposite sides of the baseline. A November 17 peak can thus pass with a November 29 return to baseline. October data cannot satisfy this test.

\begin{table*}[!t]
\centering
\caption{Source positions and lens fits for the eight candidates in rank order.}\label{tab:stars}
\footnotesize\setlength{\tabcolsep}{1.5pt}\renewcommand{\arraystretch}{1.10}
\begin{tabular*}{\textwidth}{@{\extracolsep{\fill}}rrlrrrrrrrrrrr@{}}
\hline
Rank & WFI & Label & RA & Dec & F146 & $B$ & $R_c$ & $w$ & Peak & $t_{\rm E}$ & $u_0$ & $\rho$ & $N$ \\
 &  &  & deg & deg & mag & DN s$^{-1}$ & $R_\odot$ & min & \% & hr &  &  &  \\
\hline
1 & 04 & 49789 & $80.612185$ & $-69.342431$ & 22.11 & 83.6 & 1.47$^\ddagger$ & 60.8 & 10.07 & 0.220 & 3.26 & 3.95 & 732 \\
2 & 04 & 59595 & $80.721172$ & $-69.409524$ & 22.05 & 79.7 & 1.52$^\dagger$ & 404.6 & 6.11 & 2.134 & 4.03 & 4.07 & 735 \\
3 & 06 & 47526 & $79.874220$ & $-69.284260$ & 21.85 & 112.9 & 1.62 & 295.4 & 3.76 & 1.353 & 5.07 & 5.08 & 578 \\
4 & 09 & 86508 & $80.198046$ & $-69.225584$ & 22.74 & 53.2 & 1.00 & 342.4 & 1.77 & 0.272 & 1.37 & 10.57 & 579 \\
5 & 17 & 38277 & $79.990726$ & $-69.850134$ & 21.60 & 159.9 & 1.74 & 432.5 & 2.75 & 1.803 & 6.23 & 6.29 & 720 \\
6 & 05 & 12522 & $80.227617$ & $-69.301492$ & 20.18 & 485.6 & 4.21 & 105.1 & 1.89 & 0.359 & 8.06 & 8.25 & 666 \\
7 & 02 & 15694 & $80.207507$ & $-69.440642$ & 20.29 & 441.8 & 3.24 & 138.4 & 2.07 & 0.538 & 7.02 & 7.05 & 659 \\
8 & 12 & 21251 & $79.520074$ & $-69.527499$ & 20.90 & 299.0 & 2.38 & 295.8 & 2.12 & 1.156 & 7.00 & 7.04 & 567 \\
\hline
\end{tabular*}
\par\smallskip\begin{minipage}{.98\textwidth}\footnotesize
WFI and label identify the source in the November 29 reference catalog. RA and Dec are its ICRS coordinates in decimal degrees. F146 is the catalog AB magnitude, $B$ the fitted baseline and $R_c$ the radius inferred at the LMC distance. Peak is the fitted excess over $B$ and $w$ its FWHM. $N$ counts the measurements used in the fit. Ranks 6 and 7 peaked on November 17 and all others on November 30. Figure~\ref{fig:curves} shows the model comparisons.
\par\noindent$^{\dagger}$ We estimated the color from stars of similar F146 magnitude.
\par\noindent$^{\ddagger}$ WFI04~49789 also has an estimated color. Its quoted radius assumes LMC membership, which is uncertain (Section~\ref{sec:foreground}).
\end{minipage}
\end{table*}

\begin{figure*}[!t]
\centering
\includegraphics[width=\textwidth]{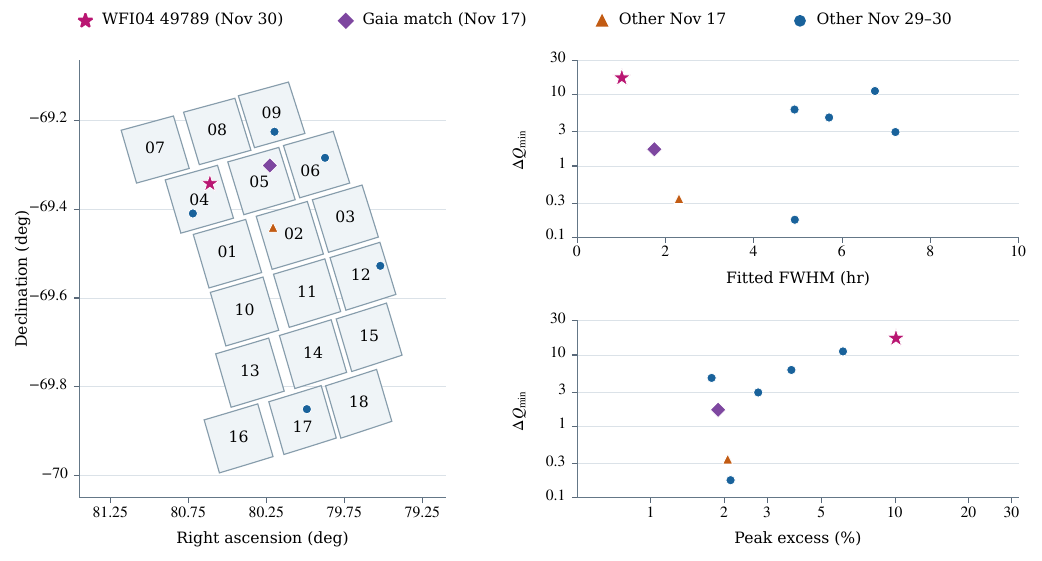}
\caption{Sky positions and model comparisons for the eight candidates. The numbers at left identify the November 29 reference detectors. The panels at right show the ranking statistic $\Delta Q_{\min}$, the improvement over the better of the harmonic and flare fits, versus fitted width and peak excess. The star marks WFI04~49789. The purple diamond marks WFI05~12522 (rank 6), the Gaia match. The triangle marks the other November 17 peak and circles the remaining November 29--30 peaks.}
\label{fig:sky}
\end{figure*}

\emph{3. The lens fit must leave no sustained brightening or dimming.} A second peak, for example, would leave a run of positive residuals. We divide each residual by $\sigma_i$, clip it at $\pm6$ and slide a window along each of the three visits separately. We sum the $n$ clipped residuals in each window and divide by $\sqrt{n}$. The absolute value of the result (the residual score) must be below six in every window. We test windows of $k=3$, 5, 8, 13, 21, 34, 55, 89 and 144 exposures. We skip windows with fewer than $\max(3,\lfloor0.75k\rfloor)$ valid measurements or a time span longer than $3k$ minutes.

\emph{4. The lens must fit better than a periodic signal.} To test for repeating peaks, we fit a constant plus sine and cosine terms at $\nu$, $2\nu$ and $3\nu$. We test periods of 8--24 hr in 20 min steps and 16 logarithmically spaced periods from 24 to 96 hr. We also test a period equal to the longer visit's duration.

Different cycle counts can fit the gaps between visits. For stars observed in multiple visits, we add frequencies spaced by at most $1/(12\mathcal T)$, where $\mathcal T$ spans the visits. We retain the November grid when adding the finer October--November grid. We refine up to four minima in $Q$ and fit up to five times per frequency to downweight outliers. We require
\begin{equation}\label{eq:contrast}
 \Delta Q_{\rm Harm}\equiv Q_{\rm Harm}-Q_{\rm Lens}>0 .
\end{equation}

\emph{5. The lens must also fit better than a flare.} A single flare can produce a short, isolated peak that a periodic model fits poorly. We adopt the flare profile of \citet{pitkin2014}, a Gaussian rise joined continuously to an exponential decline, but allow the rise and decay timescales to vary independently. For $x=t-t_{\rm f}$ the predicted flux is
\begin{equation}\label{eq:flare}
 F_{\rm Flare}(t)=B_{\rm f}+H
 \begin{cases}
 \exp[-x^2/(2s^2)] & x\leq0,\\
 \exp(-x/\tau) & x>0 .
 \end{cases}
\end{equation}
We fit a nonnegative baseline $B_{\rm f}$ and height $H$, a peak time $t_{\rm f}$ within the November time span, and rise and decay timescales $s$ and $\tau$ between 0.2 and 720 min. We use the same unbinned data, errors and loss, starting from five combinations of peak time and width. For initial loss differences between $-12$ and $10$, we try 17 additional peak times. We apply this procedure to the observations and simulations alike. Both the uniform disk and the flare have five free parameters. We require
\begin{equation}\label{eq:flarecut}
 \Delta Q_{\rm Flare}\equiv Q_{\rm Flare}-Q_{\rm Lens}>0 .
\end{equation}

We rank candidates from both visits in decreasing order of $\Delta Q_{\min}=\min(\Delta Q_{\rm Harm},\Delta Q_{\rm Flare})$, the improvement over the better-fitting variability model. We assign no formal statistical significance to this ranking.

\section{Candidate Light Curves}\label{sec:observed}

Eight light curves pass all five selection criteria (Table~\ref{tab:stars}). Two peak on November 17 and six on November 30. Their widths span 1.0--7.2 hr and peak excesses 1.8--10.1\%. Figures~\ref{fig:sky} and~\ref{fig:curves} show their locations, light curves and image sequences. For each accepted exposure, we subtract the shared image evaluated at the fitted baseline flux using the same pixel mask as in the photometry. This subtraction assumes no lensing profile.

\subsection{Individual candidates}\label{sec:events}
We compare each peak with the flare and harmonic fits in the rank order of Figure~\ref{fig:curves}. We estimate the stellar radii $R_c$ in Table~\ref{tab:stars} from the F146 magnitudes and F087$-$F158 colors using the stellar atmosphere models of \citet{Castelli2003}. We assume an LMC distance of $D_s=49.59$ kpc \citep{distance} and negligible extinction. For a star without a reliable color, we select comparison stars on the same detector with the same extension flag and reliable colors within the model grid. We use the colors of the 200 closest in F146 magnitude to estimate the median radius at the target's magnitude.

The fitted light curves and estimated stellar radii together constrain the lens properties. We illustrate these constraints for a halo lens at distance $D_l=10$ kpc with transverse speed $v_\perp=200$ km s$^{-1}$.

The Einstein time implies a lens mass
\begin{equation}\label{eq:lensmass}
\begin{aligned}
M &= \frac{c^2(v_\perp t_{\rm E})^2}{4G D_l(1-D_l/D_s)}\\
&\simeq 10^{-8}\,M_\odot
\left(\frac{t_{\rm E}}{10\,{\rm min}}\right)^2\\
&\quad\times\left(\frac{v_\perp}{200\,{\rm km\,s^{-1}}}\right)^2
\left(\frac{10\,{\rm kpc}}{D_l}\right)\\
&\quad\times\left(\frac{0.79}{1-D_l/D_s}\right).
\end{aligned}
\end{equation}
The source crossing time gives a second constraint,
\begin{equation}\label{eq:sourcecrossing}
\begin{aligned}
t_\star &= \rho t_{\rm E}=\frac{R_c D_l}{D_s v_\perp}\\
&\simeq 11.7\,{\rm min}
\left(\frac{R_c}{R_\odot}\right)
\left(\frac{D_l}{10\,{\rm kpc}}\right)\\
&\quad\times\left(\frac{49.59\,{\rm kpc}}{D_s}\right)
\left(\frac{200\,{\rm km\,s^{-1}}}{v_\perp}\right).
\end{aligned}
\end{equation}
For a known source radius and distance, $t_\star$ fixes the ratio $D_l/v_\perp$. A grazing event may constrain this ratio poorly because different combinations of $u_0$, $\rho$ and $t_{\rm E}$ can produce nearly the same peak. We impose no geometric cut on the fitted parameters.

\subsubsection{WFI04~49789}\label{sec:foreground}
WFI04~49789 strongly favors the microlensing template over both variability models. The peak is the shortest and most pronounced in the sample. The lens fit follows both shoulders of the peak, and the difference images show the excess light rising and fading at the star's position.

WFI04~49789 lacks F087 photometry. Its estimated radius at the LMC distance is $1.47\,R_\odot$, with a central 68\% range of $1.37$--$1.56\,R_\odot$ from the comparison stars.

The main uncertainty is the source distance. Among 30 M0--T9 spectral standards from the SpeX Prism Library \citep{splat2017}, an L1 dwarf \citep{spex2014} best reproduces the six available Roman magnitudes (0.044 mag rms). Assuming this classification and negligible extinction, we combine empirical temperature scales and bolometric corrections \citep{filippazzo,faherty} with the evolutionary models of \citet{sm08} to infer a distance of approximately 600 pc and a radius of $0.10$--$0.13\,R_\odot$ for ages of 100 Myr to 5 Gyr. The fitted source crossing time of 52.1 min would then require $v_\perp<R_c/t_\star$ (Equation~\ref{eq:sourcecrossing}), giving upper limits of 29 and 22 km s$^{-1}$ at 100 Myr and 5 Gyr, respectively. A reddened LMC source remains possible and would allow higher transverse speeds. A proper-motion measurement could distinguish these interpretations, but the available Roman data do not yet yield a precise proper motion. We found no archival HST or JWST/NIRCam broadband imaging of this source in MAST.

\subsubsection{WFI04~59595}
Microlensing gives the best fit to this broad peak. The star is already above baseline at the start of the longer visit and fades after the peak to its November 17 level. Despite the nearby stars, the excess light is concentrated at the target position. As for WFI04~49789, we estimate the stellar radius from stars of similar brightness because the source lacks a reliable color.

\subsubsection{WFI06~47526}
The longer visit captures a nearly symmetric peak and the return to baseline. A lens grazing the stellar limb fits modestly better than either variability model. We have no November 17 measurements and only a few points far enough before the peak to establish the initial baseline.

\subsubsection{WFI09~86508}
The shallowest brightening has a distinctive flat top. The lens fit produces this plateau as the lens crosses a stellar disk much wider than the Einstein ring. The harmonic model comes closer than the flare to matching the observed shape.

\subsubsection{WFI17~38277}
The broadest peak in the sample shows a gradual rise and fall at the star's position. We rely on November 17 for the baseline before the rise. Both variability models fit nearly as well as microlensing.

\subsubsection{WFI05~12522}

The November 17 visit ended during the brightening, leaving the decline unobserved. This star has the largest inferred radius in the sample and is the only Gaia variable match. Neither trial period from Gaia produces a significant signal in the longer Roman visit (Figure~\ref{fig:gaia}). We retain the event as a candidate, although the lens fit is only modestly preferred.

\subsubsection{WFI02~15694}
We observe both sides of this November 17 peak. The longer visit confirms the return to baseline. The lens fits substantially better than the harmonic model, but a flare fits almost as well as microlensing.

\subsubsection{WFI12~21251}
All three models fit this isolated, nearly symmetric peak almost equally well. We measure the baseline on both sides, but this is the only candidate with no earlier photometry to test whether the brightening repeats.

\subsection{Checks against variability catalogs}
We checked the candidates against independent catalogs and a search of the same Roman data. Differences in depth, cadence and angular resolution make it difficult to rule out variability from the absence of a match.

We matched variable-star lists to the nearest Roman source on each detector. For Gaia DR3 and DR4 we propagated positions using available proper motions, selected sources flagged variable and used a radius of $0.15''$. We used $0.5''$ for the \href{https://www.astrouw.edu.pl/ogle/ogle4/OCVS/lmc/}{OGLE Collection of Variable Stars}, OGLE-III long-period variables \citep{ogle3lpv}, EROS-2 \citep{kim} and the \href{https://heasarc.gsfc.nasa.gov/w3browse/all/aavsovsx.html}{AAVSO International Variable Star Index}.

WFI05~12522 lies $0.040''$ from \href{https://gea.esac.esa.int/archive/}{Gaia DR4} source 4658271162240275200. Gaia flags it as variable but assigns no preferred class. The highest classifier scores are for $\delta$~Scuti or SX~Phoenicis pulsation (0.78) and \emph{other} (0.69). Neither trial period is secure and neither shows up in the Roman data. The least-squares search gives a false-alarm probability of 0.90 for the 4.95 hr period.

None of our candidates lies within $0.15''$ of a periodic, eclipsing or slowly varying source identified by \citet{cao} in the same November 29--30 data. We use no catalog flag in selection.

\clearpage\onecolumngrid
\begin{figure*}[!ht]
\centering
\includegraphics[page=1,width=\textwidth]{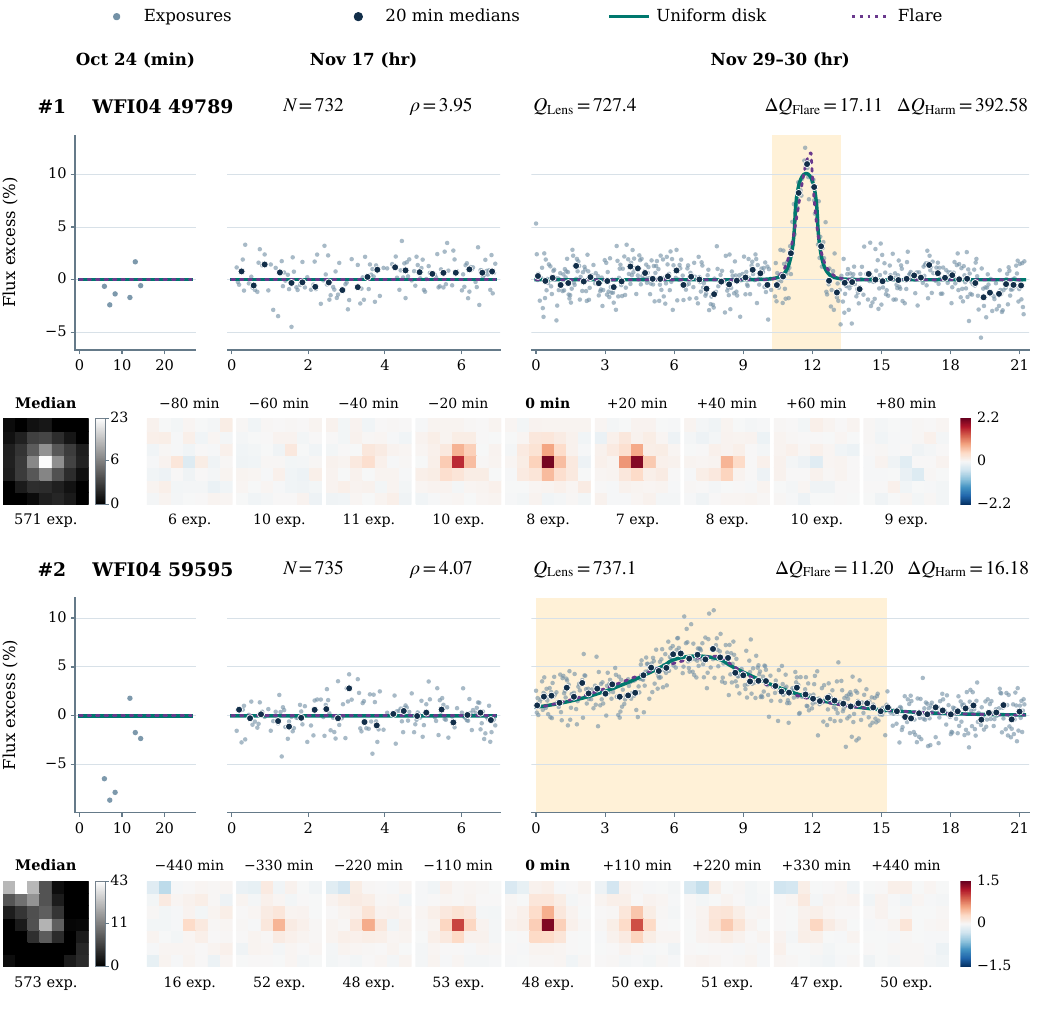}
\caption{All eight candidates ordered by decreasing $\min(\Delta Q_{\rm Harm},\Delta Q_{\rm Flare})$. Ranks follow Table~\ref{tab:stars}. Times start at the first exposure of each visit. Light points show all $N$ measurements relative to the fitted baseline and dark circles show November medians in 20 min bins with at least three points. We fit the unbinned data. The source radius $\rho$ is in Einstein units. Positive $\Delta Q_X=Q_X-Q_{\rm Lens}$ favors lensing. At left, the median $7\times7$ pixel F146 image from the entire visit containing the peak uses a square-root stretch. The nine difference images show median excesses over the shared image at baseline in the shaded interval. Labels above the difference images give the bin centers in minutes from the fitted peak. Counts below each image give the number of exposures (exp.) contributing to its central pixel. Bin widths are $w/4$ rounded up to a multiple of 10 min, with a 20 min minimum. Both bars give DN s$^{-1}$ per pixel. The grayscale bar shows the median flux and the linear red--blue bar shows the excess. Red indicates positive excess, blue negative excess and gray missing data. Except for WFI05~12522, whose decline was unobserved, the candidates show plausible to compelling microlensing light curves. The difference images are consistent with flux changes from individual point sources.}
\label{fig:curves}
\end{figure*}

\begin{figure*}[!ht]
\centering
\addtocounter{figure}{-1}
\renewcommand{\theHfigure}{\arabic{figure}.part2}
\includegraphics[page=2,width=\textwidth]{f3.pdf}
\caption{\emph{Continued.} Candidates ordered by decreasing $\min(\Delta Q_{\rm Harm},\Delta Q_{\rm Flare})$. Positive $\Delta Q_X=Q_X-Q_{\rm Lens}$ favors lensing. Times start at the first exposure of each visit. Circles show 20 min medians of the November data. Each strip begins with the median F146 image for the visit containing the peak. The shaded interval supplies the nine difference images, labeled in minutes from peak. Counts below each image give the number of exposures (exp.) at the central pixel. The grayscale bar shows median flux on a square-root scale and the red--blue bar shows excess flux on a linear scale, both in DN s$^{-1}$ per pixel. Gray indicates missing data. Except for WFI05~12522, whose decline was unobserved, the candidates show plausible to compelling microlensing light curves. The difference images are consistent with flux changes from individual point sources.}
\end{figure*}

\begin{figure*}[!ht]
\centering
\addtocounter{figure}{-1}
\renewcommand{\theHfigure}{\arabic{figure}.part3}
\includegraphics[page=3,width=\textwidth]{f3.pdf}
\caption{\emph{Continued.} Candidates ordered by decreasing $\min(\Delta Q_{\rm Harm},\Delta Q_{\rm Flare})$. Positive $\Delta Q_X=Q_X-Q_{\rm Lens}$ favors lensing. Times start at the first exposure of each visit. Circles show 20 min medians of the November data. Each strip begins with the median F146 image for the visit containing the peak. The shaded interval supplies the nine difference images, labeled in minutes from peak. Counts below each image give the number of exposures (exp.) at the central pixel. The grayscale bar shows median flux on a square-root scale and the red--blue bar shows excess flux on a linear scale, both in DN s$^{-1}$ per pixel. Gray indicates missing data. Except for WFI05~12522, whose decline was unobserved, the candidates show plausible to compelling microlensing light curves. The difference images are consistent with flux changes from individual point sources.}
\end{figure*}

\begin{figure*}[!ht]
\centering
\addtocounter{figure}{-1}
\renewcommand{\theHfigure}{\arabic{figure}.part4}
\includegraphics[page=4,width=\textwidth]{f3.pdf}
\caption{\emph{Continued.} Candidates ordered by decreasing $\min(\Delta Q_{\rm Harm},\Delta Q_{\rm Flare})$. Positive $\Delta Q_X=Q_X-Q_{\rm Lens}$ favors lensing. Times start at the first exposure of each visit. Circles show 20 min medians of the November data. Each strip begins with the median F146 image for the visit containing the peak. The shaded interval supplies the nine difference images, labeled in minutes from peak. Counts below each image give the number of exposures (exp.) at the central pixel. The grayscale bar shows median flux on a square-root scale and the red--blue bar shows excess flux on a linear scale, both in DN s$^{-1}$ per pixel. Gray indicates missing data. Except for WFI05~12522, whose decline was unobserved, the candidates show plausible to compelling microlensing light curves. The difference images are consistent with flux changes from individual point sources.}
\end{figure*}

\clearpage

\begin{figure*}[!ht]
\centering
\includegraphics[width=\textwidth]{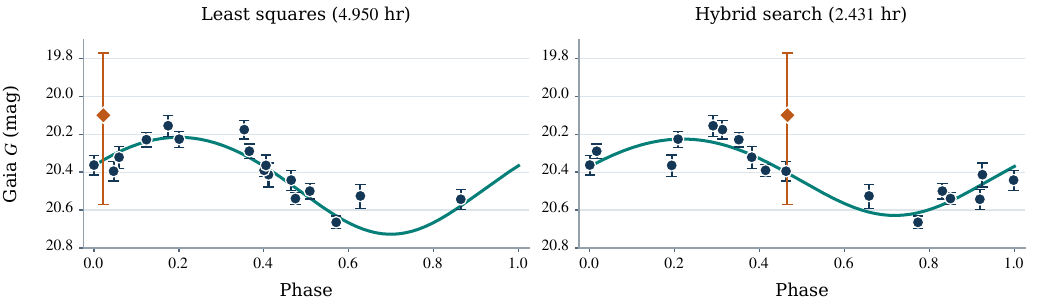}
\caption{Gaia DR4 photometry of WFI05~12522 folded at the trial periods from the least-squares (left) and hybrid (right) searches. Phase zero is the first Gaia observation. Both panels show the same 18 transits. Blue circles have flux signal-to-noise ratios above 10 and the orange diamond has a ratio of 2.8. The curves show sinusoids fitted to the fluxes with inverse-variance weights at each trial period. Neither period is established.}
\label{fig:gaia}
\end{figure*}

\twocolumngrid

\section{Injection and recovery in a Galactic halo}\label{sec:halo}
We inject microlensing events and flares into the observed light curves to measure how often each passes our selection (Appendix~\ref{app:sim}).

\subsection{Simulated lenses and sources}
For the population simulations we place all sources at the LMC distance of 49.59 kpc, including possible foreground stars. We draw lenses from a spherical Navarro--Frenk--White (NFW) halo \citep{nfw}. We weight the halo density along each sightline by the physical Einstein radius $R_{\rm E}=v_\perp t_{\rm E}$. We assume a nonrotating halo with a Gaussian velocity dispersion of 156 km s$^{-1}$ per axis and include observer and source motion.

Our 6,912 test stars represent 1,662,174 sources with a positive baseline and at least 450 valid November 29--30 measurements before final masking and sky corrections. All eight candidates qualify. We sample four lens distances per star and test 47 masses from $10^{-6}$ to $10\,M_\oplus$ on the same trajectories. We assume geometric optics, so results at the lowest masses are exploratory due to neglecting wave optics. The primary trials cover $0<u_0<3$. At low lens masses, the angular radius of the source can exceed three Einstein radii. To include all possible stellar-disk crossings in our event-rate calculation, we therefore extend the injections to $u_0=\rho_\star$ whenever the injected source radius $\rho_\star>3$.

\begin{figure*}[!t]
\centering
\includegraphics[width=\textwidth]{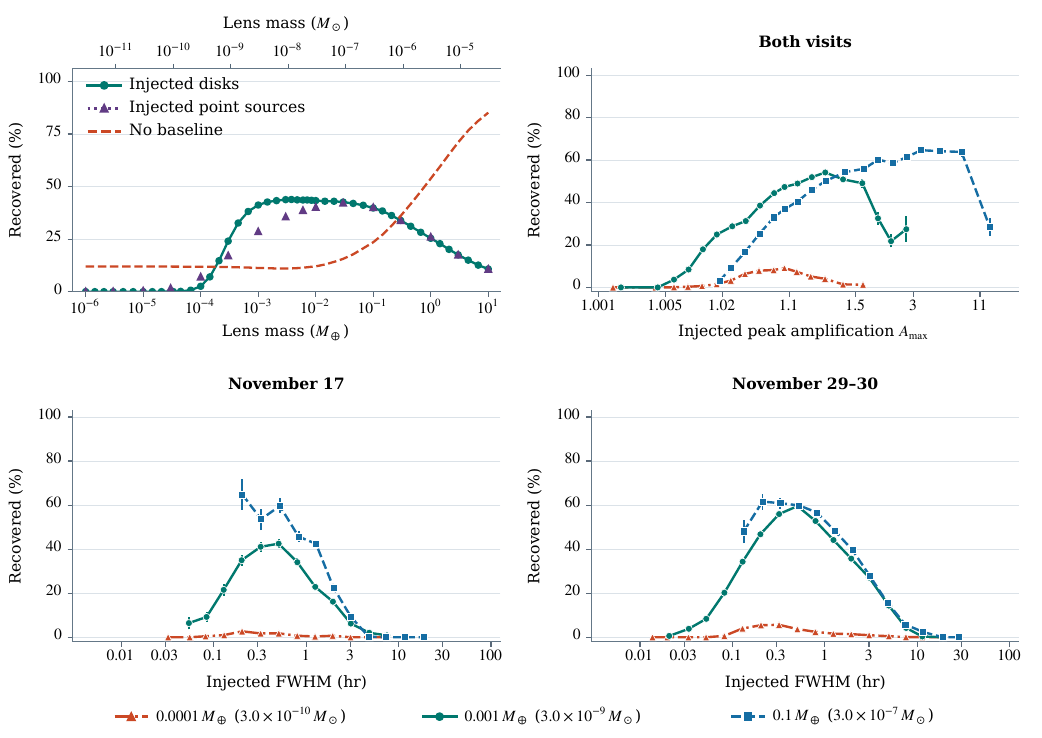}
\caption{Recovery of simulated events with $0<u_0<3$ for lenses drawn from the NFW halo. The top panels combine both November visits. Top left, recovery versus lens mass for injected uniform disks and, at 16 masses, injected point sources. We apply the same finite-source fit to both sets. The dashed curve shows the fraction of disk injections lacking a measurement more than 1.5 true FWHM from the peak on one or both sides. Top right, disk recovery versus injected peak amplification for the three masses in the legend. The bottom panels show disk recovery versus injected full width at half maximum (FWHM) for peaks injected on November 17 (left) and November 29--30 (right). We apply the same joint selection to both visits. For amplification and width, we plot the recovery fraction at the weighted median of each bin with at least 30 injections. Width bins span 0.2 dex. Bars show the 16th to 84th percentiles from resampling stars within each detector and group. We weight trials by the number of sources represented, the sightline integral, the relative speed and the total duration of the available November windows.}
\label{fig:halosel}
\end{figure*}

\subsection{Detection efficiency}
We inject signals only in November and retain the October baseline. We apply the same trigger, fits and five tests as for the real data. Recovery also requires a peak-time match within half the injected FWHM or 3 min, whichever is larger. We recover 22.6\% of the primary uniform-disk events before weighting and 23.3\% after weighting by event rate at each mass and averaging equally over masses (Appendix~\ref{app:rates}).

A finite source can prolong a short event or dilute its peak (Figure~\ref{fig:halosel}). At $0.001\,M_\oplus$ the weighted recovery is 42\% for stellar disks and 29\% for point sources on the same trajectories. At $10^{-4}\,M_\oplus$ the peak dilution dominates and recovery falls to 2.8\% and 7.1\%, respectively. At higher masses, long events often leave too little baseline. At $1\,M_\oplus$ we recover 25\% of all primary events and 55\% of those with baseline measurements on both sides of the peak.

\subsection{Flares that pass the lensing selection}
Of 3,456 simulated flares, 4.1\% pass all five tests and match the injected peak time. Slowly rising flares account for most of these cases. Predicting contamination requires the flare rate and the distribution of flare shapes in this field (Appendix~\ref{app:flares}).

\begin{figure*}[!t]
\centering
\includegraphics[width=\textwidth]{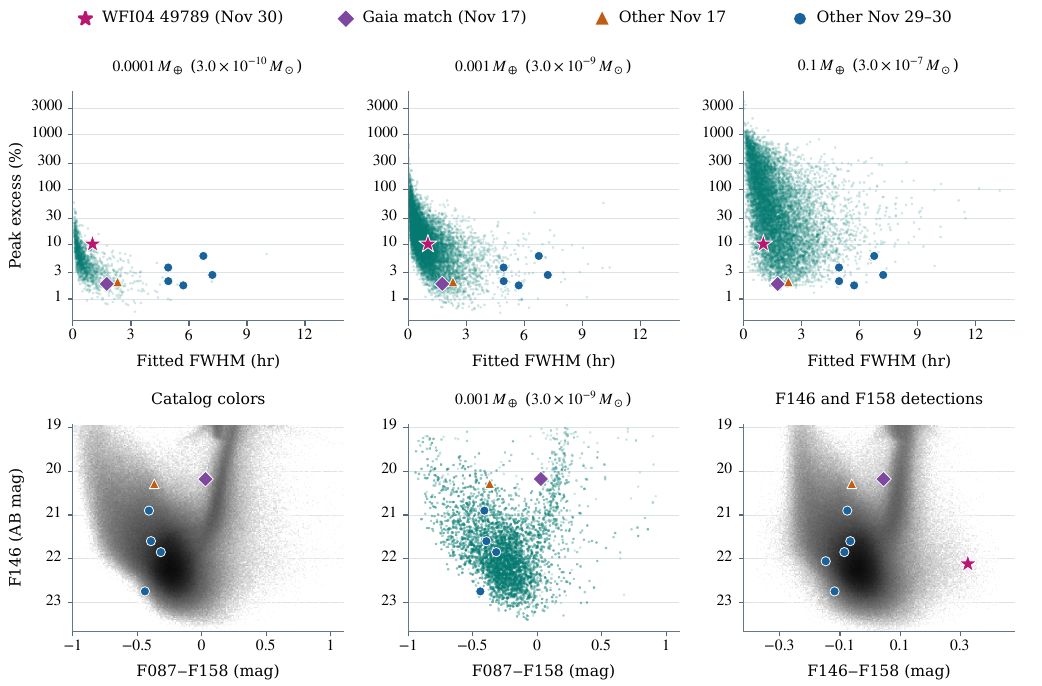}
\caption{Observed candidates and recovered finite-source events simulated in an NFW halo. The magenta star marks WFI04~49789 (rank 1) and the purple diamond marks WFI05~12522 (rank 6), the Gaia match. The orange triangle marks the other November 17 peak and blue circles mark the remaining November 29--30 peaks. Teal points show individual disk trials with $0<u_0<3$ that pass all five tests and the peak-time match. Top, fitted widths and excesses for three masses. Three recoveries with very large fitted excesses lie outside the panels. Bottom left and center, the six candidates with reliable F087$-$F158 colors against the catalog and the recovered $0.001\,M_\oplus$ trials. Of 11,808 recoveries, 10,185 have measured colors and 10,168 lie within the plotted limits. Bottom right, all eight candidates have F158 measurements, including rank 1. Darker shades indicate higher catalog counts per bin. The simulated points illustrate the sampled population before rate weighting.}
\label{fig:halocmd}
\end{figure*}

\subsection{Comparison with the observed peaks}
The observed peaks are broader than expected at the mass where our limit is strongest, $1.35\times10^{-9}\,M_\odot$. We set aside WFI04~49789 because it may lie in the foreground (Section~\ref{sec:foreground}). Six of the remaining seven candidates have fitted widths above two hours, compared with only 4.7\% of predicted detections at this mass. For seven independent events drawn from this distribution, the nominal binomial probability of observing six or more events with widths above two hours is approximately $10^{-7}$. Figure~\ref{fig:halocmd} compares the candidates with simulations at three masses.

The number of peaks in each visit agrees with the simulations (Appendix~\ref{app:coverage}). Only three of seven candidates have baseline measurements on both sides of the peak in the same visit, compared with 96\% of expected detections at this mass. More massive lenses, stellar variability or photometric systematics could account for the longer durations.

\begin{figure*}[!t]
\centering
\includegraphics[width=0.90\textwidth]{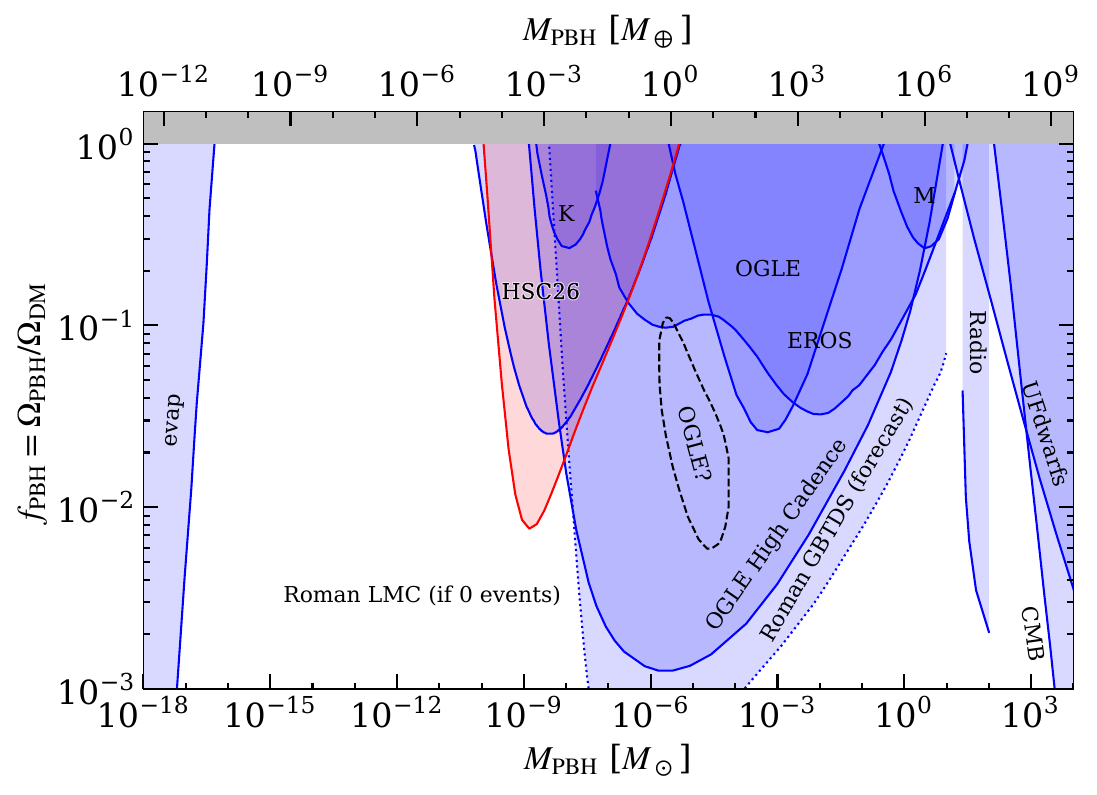}
\caption{The red curve shows the 95\% upper limit on the fraction of dark matter in primordial black holes (PBHs) of a single mass if none of our eight Roman LMC candidates is due to PBH lensing. The tightest limit is $f < 0.76\%$ at $1.35\times10^{-9}\,M_\odot$. The expected counts include both the harmonic and flare cuts. The red shading marks fractions excluded under this assumption for an NFW halo and the velocity distribution of Section~\ref{sec:halo}. Solid blue curves show microlensing limits from Kepler \citep[K,][]{griest2014}, MACHO \citep[M,][]{alcock2001}, EROS \citep{tisserand}, high-cadence OGLE \citep{shortogle}, OGLE observations of the Galactic bulge \citep{niikuraogle}, and Subaru/HSC observations of M31 \citep[HSC26,][]{sugiyama2026}. The dashed black contour shows the masses and halo fractions inferred if the short OGLE bulge events are due to PBHs \citep{niikuraogle}. The remaining solid blue curves show limits from PBH evaporation \citep{Hawking1974BlackHoleExplosions,carr2010,lehmann2018}, radio emission \citep{manshanden2019}, the cosmic microwave background \citep{alihaimoud2017}, and ultrafaint dwarf galaxies \citep{brandt2016}. The dotted blue curve shows the forecast for the Roman Galactic Bulge Time Domain Survey \citep{deroccoroman}. We adapted the comparison plot from \href{https://github.com/bradkav/PBHbounds}{\texttt{PBHbounds}} \citep{pbhbounds}.}
\label{fig:pbhbounds}
\end{figure*}

\section{Constraints on primordial black hole dark matter}\label{sec:rate}
We infer the fraction $f$ of Galactic halo dark matter in primordial black holes (PBHs) under two assumptions. Zero PBH events give an upper limit, while seven give a count-based estimate.

\subsection{Expected detections}
We predict detections by combining the halo event rate with the observing time and detection efficiency for each star in each November visit.

For lenses of a single mass $M$ and local density $\rho_0$, the expected number of detections summed over sources $j$ and November visits $k$ is
\begin{align}
 N_{\rm det}&=\frac{2\rho_0}{M}\sum_{j,k}T_{jk}\int_0^{D_s}
 g_j(D) R_{\rm E}(D)\,U_{jk}(D)\,dD,\\
 U_{jk}(D)&=\int_0^{\max(3,\rho_\star)}
 \left\langle v_\perp\epsilon_{jk}(D,v_\perp,u_0)\right\rangle\,du_0 .
\end{align}
Here $T_{jk}$ is 6.884 or 21.206 hr for the respective search windows, and zero if star $j$ was outside the footprint of visit $k$. We define $g_j(D)$ as the halo density at distance $D$ on sightline $j$ divided by the halo density at the Sun. The brackets average over velocities, and $\epsilon_{jk}$ averages the probability of recovery over peak times within visit $k$, using all visits for the joint fits.

The rate counts lenses that cross a narrow strip along the line of sight. In time $dt$ a lens travels $v_\perp\,dt$. The interval $du_0$ corresponds to a strip of width $R_{\rm E}\,du_0$ on each side. Multiplying by the layer thickness $dD$ gives a volume $2R_{\rm E}\,du_0\,v_\perp\,dt\,dD$. These are physical lengths, so no further factor of $D^2$ enters.

Each recovered injection represents a different number of expected events. We draw the visit in proportion to its duration and the distance from Equation~\ref{eq:halodraw}. To recover the absolute rate, we multiply by the star's total November observing time and by the integral of $g_j R_{\rm E}$ along its line of sight. We also weight by $v_\perp$ because faster lenses sweep out more area per unit time.

Each trial carries the width of the interval in $u_0$ that it represents. For example, if $\rho_\star=4$, the draw between 0 and 3 has weight 3 and the draw between 3 and 4 has weight 1. We average the contributions from the four distance draws for each star and multiply by the number of stars it represents.

The expected count scales linearly with the PBH fraction. We write the local PBH density as $\rho_0=f\rho_{\rm DM,0}$, with $\rho_{\rm DM,0}=0.010\,M_\odot\,{\rm pc}^{-3}$ \citep{mcmillan}. If a full halo of PBHs of mass $M$ gives $N_1(M)$ detections, a fraction $f$ gives $fN_1(M)$ in expectation.

We measure how often a real lensing signal would enter our candidate list. Of 1,891,772 simulated disk events, 348,226 passed the five tests and matched the injected peak time. These tests cannot tell us how many of the eight observed candidates are PBH events. We therefore report results for two assumed counts.

\subsection{Upper limit if none of the candidates is due to PBHs}
Assuming zero PBH events, we find the halo fraction at each mass for which the probability of no detections falls to 5\%.

For Poisson counts, the probability of detecting zero PBH events is $\exp[-fN_1(M)]$. Setting this probability to 0.05 gives the one-sided 95\% upper limit
\begin{equation}\label{eq:f95}
 f < \frac{-\ln(0.05)}{N_1(M)} .
\end{equation}

Our strongest sampled limit occurs at $M=1.35\times10^{-9}\,M_\odot$, where $N_1=393$ and $f<0.76\%$ (Figure~\ref{fig:pbhbounds}).  The limit lies below 1\% at all sampled masses from $9.01\times10^{-10}$ to $3.00\times10^{-9}\,M_\odot$.

The limit weakens at both ends of the mass range. At $10^{-10}\,M_\odot$, we recover 99 trials on 73 stars, giving $N_1=2.16$ (1.88--2.44). Even if there are no PBH events, these data cannot exclude a full halo at that mass. At low mass, finite source size suppresses the peak. At high mass the event rate falls and the observing windows increasingly limit recovery.

The confidence level accounts for Poisson fluctuations at fixed halo and source models, with all sources at the LMC distance. Uncertainties in the source radii and the distribution of relative velocities affect the durations and hence the recovery probability. The velocity distribution also enters the rate directly. If we apply further tests to reject artifacts or variable stars, we must also measure how often those tests reject real lensing events.

Figure~\ref{fig:pbhbounds} compares our conditional limit with other searches. For the OGLE Galactic bulge survey, we also show the region inferred if PBHs produced the short events \citep{niikuraogle}. For Subaru/HSC we show only the upper limit \citep{sugiyama2026} because \citet{mrozHSC} identified the candidates as variable stars.

\subsection{Dependence on candidate classification}
We estimate the PBH fraction implied by ranks 2--8, including the Gaia match WFI05~12522. We set aside WFI04~49789 because its distance is uncertain. The search efficiency stays fixed because selection used no catalog veto.

If we attribute $N_{\rm BH}$ candidates to PBHs, the maximum-likelihood estimate from the count alone is
\begin{equation}\label{eq:dm_fraction}
 f = \frac{N_{\rm BH}}{N_1(M)} .
\end{equation}

At $1.35\times10^{-9}\,M_\odot$, seven events imply $f=7/393\simeq1.8\%$ for $N_1=393$. The central 68\% Poisson confidence interval is 1.1--2.7\%. Setting the Poisson probability of seven or fewer events to 0.05 gives $f<3.34\%$ at 95\% confidence. As discussed in Section~\ref{sec:halo}, the durations disfavor this single-mass interpretation. For completeness, treating all eight candidates as possible
PBH events, without rejecting any candidate or subtracting
a background, gives a conservative one-sided 95\% upper
limit of $f<3.67\%$ at
$M=1.35\times10^{-9}\,M_\odot$.
This constraint is independent of the classification of
individual candidates, subject to our adopted halo,
source, and detection-efficiency models.

At higher masses, seven events require a larger halo fraction. At $3\times10^{-9}\,M_\odot$ ($0.001\,M_\oplus$) we expect $N_1=314$. The zero-event 95\% upper limit is $f<0.95\%$, and the seven-event estimate is $f\simeq2.2\%$. At $0.01\,M_\oplus$ and $0.1\,M_\oplus$, a full compact halo gives 78.7 and 21.5 expected detections, respectively. The corresponding estimates are $f\simeq8.9\%$ and $33\%$. These estimates use only counts and omit light-curve shapes.

Unbound planetary bodies could produce short events, but their estimated local density is much lower than the density inferred from seven events. Extrapolating the fiducial mass function of unbound objects from \citet[Equation~(11)]{derocco2024} with their local stellar density of $0.1\,{\rm pc}^{-3}$ gives $\sim3\times10^{-6}\,M_\odot\,{\rm pc}^{-3}$ in the decade of mass centered on $3\times10^{-9}\,M_\odot$. At this mass, the seven-event halo interpretation implies a local PBH density of $\sim2.2\times10^{-4}\,M_\odot\,{\rm pc}^{-3}$, roughly 70 times this estimate for all unbound bodies in that mass interval. Note that the spatial and velocity distributions of unbound planets may differ substantially from those of halo dark matter, but the order of magnitude should be illustrative.

\section{Conclusions}\label{sec:conclusions}

We searched 1,811,804 stellar light curves for short-duration
microlensing events in two Roman F146 visits to the LMC.
The visits provide up to 28.09 hr of monitoring at
approximately two-minute cadence, supplemented by earlier
October photometry for 1,569,104 stars.

Our scene-modeling photometry separates persistent light from variations in stellar flux and the local sky. We fitted a shared image for each star within each November visit and calibrated each detector image separately.
We identified eight microlensing candidates that favor a
finite-source point-lens model over both harmonic and
flare models of stellar variability. The highest-ranked
candidate, WFI04 49789, exhibits a nearly symmetric
10\% brightening lasting approximately one hour.
Its colors, however, suggest that it may be a foreground
ultracool dwarf.

If the remaining seven candidates are due to PBHs of
mass $1.35\times10^{-9}\,M_\odot$, where our sensitivity
is greatest, their abundance implies that PBHs constitute
approximately $1.8\%$ of Galactic halo dark matter.
The inferred fraction increases for more massive lenses.
Conversely, if none of the candidates is due to PBHs,
our strongest one-sided 95\% upper limit is $f<0.76\%$
at the same mass. Even treating all eight candidates as
possible PBH events gives a conservative upper limit
of $f<3.67\%$.

The observed event properties present an intriguing
challenge to the simplest PBH interpretation.
Six of the seven candidates have widths exceeding two
hours, compared with only 5\% of simulated detections
at the mass of maximum sensitivity. The observed peaks
also appear less amplified than predicted.

Previously unrecognized stellar variability could account
for some or all of these events. Alternatively, different
lens masses or a population with lower transverse velocities
could produce longer events. Extended dark matter lenses
with angular sizes comparable to those of the source
stars could modify both the durations and peak
amplifications \citep{Croon2020}. Six of these seven candidates have best-fitting trajectories close to the stellar limb ($0.975<u_0/\rho<1$), although for five of the six, trajectories that miss the stellar disk entirely fit nearly as well ($\Delta Q<1.2$). Our injection simulations also frequently recover grazing solutions for intrinsically non-grazing events, suggesting that this clustering may largely reflect a degeneracy in the light-curve fits.

Establishing the nature of these candidates will require
further observations and analysis. Independently of their
interpretation, our results demonstrate that even a single
day of Roman observations of the Magellanic Clouds can
probe percent-level contributions to dark matter from
compact objects with masses of order $10^{-9}\,M_\odot$.

\paragraph{Data availability}
The Level 2 images and Level 4 catalogs are available from \href{https://mast.stsci.edu/}{MAST} under program 1018, CAR-166.0 and CAR-166.1, F146. We use programs 1006 and 1008 for auxiliary colors. Program 1008 also supplies the October 24 F146 baseline. The first F146 exposure on November 29 defines the source labels on each detector. Upon acceptance, we will release the photometry and the code needed to reproduce the analysis.

\begingroup
\renewcommand{\thelinenumber}{}
\begin{acknowledgments}
\nolinenumbers
This work uses NASA Roman commissioning programs 1018 (\mbox{CAR-166.0} and \mbox{CAR-166.1}), 1008 (\mbox{CAR-140}) and 1006 (\mbox{CAR-138}). NASA's Science Mission Directorate supports Roman. We used data from the Mikulski Archive for Space Telescopes at STScI, operated by the Association of Universities for Research in Astronomy under NASA contract NAS5-26555. We thank Jay Anderson for making the Roman ePSF library available, which we used for a comparison. We thank Dan Huber for feedback on our photometry and candidates. We used the University of Hawai`i Koa cluster for our computations. The technical support and advanced computing resources from University of Hawaii Information Technology Services – Research Cyberinfrastructure, funded in part by the National Science Foundation CC* awards \# 2201428 and \# 2232862 are gratefully acknowledged. We used data from ESA's Gaia mission processed by the Gaia Data Processing and Analysis Consortium, as well as the OGLE and EROS-2 surveys and the AAVSO variable-star index via HEASARC. The authors thank the organizers (including Dan Huber) and participants of the Roman Rally (December 14-18, 2026) which originated this work. IS acknowledges NASA ROSES grants 80NSSC24K1489 and 24-ADAP24-0074, and contract number 80NM0018F0610 via a JPL sub-award.

\textbf{AI disclosure.} We used OpenAI Codex, a generative AI tool, to develop and run the photometry, microlensing search and injection tests, analyze the results, prepare the figures and tables, and draft and revise portions of this manuscript.
\end{acknowledgments}

\endgroup

\facilities{Nancy Grace Roman Space Telescope (WFI)}
\software{Astropy, NumPy, SciPy, Matplotlib, h5py, ASDF, GWCS, PyArrow, pandas}

\appendix
\section{Microlensing and flare simulations}\label{app:sim}
\setcounter{equation}{0}
\renewcommand{\theHequation}{\Alph{section}.\arabic{equation}}

We describe how we generate the events in Section~\ref{sec:halo}, measure the recovery probability and compare the simulated detections with the observed sample.

\subsection{Lens distances and transverse velocities}\label{app:halo}

We assume that the lenses trace a spherical Navarro--Frenk--White (NFW) profile \citep{nfw},
\begin{equation}
 \rho_{\rm h}(r)\propto [x(1+x)^2]^{-1},\qquad x=r/r_s ,
\end{equation}
where $r$ is Galactocentric radius. We adopt the halo scale radius $r_s=19.6$ kpc and the solar Galactocentric radius $R_0=8.21$ kpc from the best-fitting model of \citet[Table~3]{mcmillan}. We place the Sun $14$ pc above the Galactic midplane \citep{binney1997}.

Two factors determine how often we draw a given lens distance. Denser regions contain more lenses, and a larger Einstein radius lets a lens pass farther from the line of sight for the same $u_0$. At fixed mass and speed, we therefore weight the halo density by the physical Einstein radius $R_{\rm E}=v_\perp t_{\rm E}$ \citep[see][Equation~(17)]{batista}. For star $j$ we draw distances from
\begin{equation}\label{eq:halodraw}
 p_j(D_l)\propto \rho_{\rm h}[r_j(D_l)]\sqrt{D_l(1-D_l/D_s)} .
\end{equation}
We normalize this sampling distribution between the Sun and $D_s=49.59$ kpc. We include the speed factor separately in the rate integral (Section~\ref{sec:rate}).

We use the same velocity distribution at every lens distance. In a nonrotating halo we draw each Galactocentric velocity component independently from a Gaussian with mean zero and dispersion $220/\sqrt{2}=156$ km s$^{-1}$, similar to \citet{tisserand}. The line of sight moves with both the observer and the source. At a fraction $x_l=D_l/D_s$ of the distance to the source, the lens crosses it at speed
\begin{equation}
 v_\perp=\left|\boldsymbol v_l-(1-x_l)\boldsymbol v_o
                         -x_l\boldsymbol v_s\right|.
\end{equation}
Here $\boldsymbol v_l$, $\boldsymbol v_o$ and $\boldsymbol v_s$ are the velocities of the lens, observer and source projected onto the sky in the same Galactocentric frame. We adopt a circular speed of 233.1 km s$^{-1}$ \citep{mcmillan} and solar peculiar motion $(11.1,12.24,7.25)$ km s$^{-1}$ \citep{solar}. For the observer we add the Earth's barycentric velocity at the midpoint of the November visit containing the injected peak as an approximation to Roman's orbital motion. For the sources we add to the solar motion the transverse velocity corresponding to the LMC proper motion $(\mu_{\alpha*},\mu_\delta)=(1.910,0.229)$ mas yr$^{-1}$ \citep{kallivayalil}. We neglect internal LMC motions, perspective gradients and a Galactic escape-speed cutoff.

\subsection{Sampling stars and lens trajectories}\label{app:draws}

The injection sample represents stars with a positive baseline and at least 450 valid November 29--30 measurements. We assess eligibility before applying the additional pixel masks and sky corrections. These criteria admitted 1,662,174 sources, including 608,598 flagged as extended and 14,715 with a neighbor within three pixels. All eight candidates qualify. We compute expected counts for the eligible population without extrapolating to the other sources.

We randomly selected 384 stars per detector in three groups to sample a range of crowding and color coverage. The first 192 had no extension flag, no neighbor within three pixels and a reliable color in the range of the 4500--13,000 K models. We drew 128 more from the remaining stars with reliable colors and 64 from those without reliable colors. The three groups contain 935,418, 493,578 and 233,178 eligible stars across the field. Within each detector and group, each sampled star represents the number of eligible stars divided by the number drawn.

For each of the 6,912 stars, we divided the distance distribution in Equation~\ref{eq:halodraw} into four intervals of equal probability. We drew one distance from each interval and an independent lens velocity at each distance. For $0<u_0<3$, weighting the 27,648 draws by their contribution to the event rate before selection gives a median speed of 257 km s$^{-1}$ (central 68\% range 152--384) and a median distance of 11.0 kpc (4.0--25.3 kpc). For sources without reliable colors we drew a comparison star's color at each distance and inferred a radius at the target's F146 magnitude (Section~\ref{sec:events}).

We draw the peak time uniformly over the November observing time for each star. We omit the gap between visits and count the full duration of each visit that covered the star before masking. Missing measurements then reduce the chance of recovery. For example, 5,050 stars were in both visits, but only 4,999 retained November 17 measurements. We keep the other 51 in the simulation. Of the 6,912 stars, 6,272 also have October data.

We reused each trajectory and radius at 47 masses spanning $10^{-6}$ to $10\,M_\oplus$. We also injected point sources on the same trajectories for a quarter of the stars in each group at 16 of these masses.

A low-mass lens can cross the face of a star even at a large impact parameter in Einstein units. As the mass decreases, the Einstein radius shrinks but the time to cross one projected stellar radius, $t_\star=R_cD_l/(D_sv_\perp)$, stays fixed. To cover the entire disk, we sample $0<u_0<\max(3,\rho_\star)$, where $\rho_\star$ is the injected stellar radius in Einstein units. We always draw one trajectory uniformly over $0<u_0<3$. If $\rho_\star>3$, we draw another uniformly over $3<u_0<\rho_\star$ at the same peak time.

We test 1,299,456 uniform-disk events with $u_0<3$, 592,316 additional disk crossings with $u_0>3$ and 110,592 point-source controls.

\subsection{Injecting and recovering microlensing events}\label{app:recovery}

We add the simulated brightening directly to the measured November fluxes. We average the excess amplification over each exposure using seven midpoints, with adaptive quadrature for sharp peaks and crossings of the stellar limb. We multiply this excess by the target flux in the November 29--30 shared image. For the 50 stars with no usable measurements in that visit we use the positive flux estimate that qualified the star for injection.

We recompute the noise in each November visit after adding the signal. Because the test stars were excluded from the spatial calibration, the same correction maps apply with and without the signal. We leave the October measurements and errors unchanged. They constrain the fits but do not enter the trigger score.

We require the peak-time match in Section~\ref{sec:halo} to avoid counting an unrelated brightening. For stars without October measurements we use only the November data in the fits. None of the 6,912 original light curves passed all five tests before injection.

The simulations retain the masks and pixel diagnostics of the observed light curves and omit additional shot noise and saturation at peak. We assume geometric optics throughout, so the lowest masses are exploratory.

A test on the individual images checks whether the photometry preserves an injected brightening. For each candidate we added a Gaussian pulse with the fitted peak excess and width to the accepted stamps from the peak visit, using the same ePSF and fixed variance model as in the photometry. After refitting the shared image, the change in differential flux reproduced the injected signal up to a constant to better than $10^{-8}$ DN s$^{-1}$ for all eight stars. This tests the response to a source with the assumed ePSF. Errors in that profile or changes in pixel flags during a real brightening could alter the response.

\subsection{Recovery fractions and uncertainties}\label{app:rates}

Of 1,299,456 primary disk injections, 293,987 pass the five tests and 293,983 also match the injected peak time (22.6\% before weighting). Weighting by the event rate at each mass and averaging equally over the 47 masses gives 23.3\%. For true widths of 6--12 min, we recover 14,492 of 63,898 injections (22.0\% after weighting).

To isolate the effect of source size, we compare uniform disks with point sources on the same trajectories. We fit both sets of light curves with the uniform-disk model. The weighted recovery fractions for disks and point sources are 42.0\% and 28.6\% at $0.001\,M_\oplus$, respectively, and 2.8\% and 7.1\% at $10^{-4}\,M_\oplus$.

At higher masses, the observing windows often provide too little baseline on one or both sides of the peak. At $1\,M_\oplus$, 53.8\% of primary disk trials lack two-sided coverage at the true width. We recover 25.4\% of all primary trials at this mass and 54.5\% of those with coverage (Figure~\ref{fig:halosel}). Selection uses the fitted width.

To estimate sampling uncertainties, we resample stars within each detector and group. We keep all trials for a given star together because they share the same noise and intrinsic variability. We use 3,000 bootstrap samples for the amplification and width bins and 1,500 for the expected counts.

\subsection{Simulated flare profiles}\label{app:flares}

We injected one flare into each of 3,456 randomly chosen light curves (192 per detector) using the model in Equation~\ref{eq:flare}. We drew the peak time uniformly over the longer visit and sampled the FWHM and peak excess uniformly in logarithm over 15--100 min and 2--12\%, respectively. The rise from half maximum to peak occupied 10, 30, 50 or 70\% of the FWHM in equal numbers. We averaged the flare over 21 subintervals per exposure and repeated the search.

The fraction of flares that resemble microlensing depends strongly on the rise time. For rise fractions of 10, 30, 50 and 70\%, we selected 0, 4, 29 and 108 of the 864 flares in each group, respectively. These 141 flares passed all five tests and matched the injected peak time. The observed sample provides no independent validation of the flare threshold.

\subsection{Visit timing and baseline coverage}\label{app:coverage}

We compare the seven candidates other than WFI04~49789 with the predicted detections for $1.35\times10^{-9}\,M_\odot$ lenses.

The two visits differ in duration, sky coverage and recovery probability. After accounting for these differences, we expect 10.7\% of detections at this mass on November 17. Two of the seven candidates peak in that visit. For seven independent halo events the binomial probability of at least two November 17 peaks is 17\%.

For the baseline comparison we count a peak as bracketed within a visit if that visit includes measurements more than $1.5w$ before and after the fitted maximum. The search itself allows the two November visits to supply opposite sides of the baseline. Only WFI05~12522, whose decline was unobserved, has a fitted width below two hours among these seven events.

\par


\clearpage
\begin{thebibliography}{}
\expandafter\ifx\csname natexlab\endcsname\relax\def\natexlab#1{#1}\fi
\providecommand{\url}[1]{\href{#1}{#1}}
\providecommand{\dodoi}[1]{doi:~\href{http://doi.org/#1}{\nolinkurl{#1}}}
\providecommand{\doeprint}[1]{\href{http://ascl.net/#1}{\nolinkurl{http://ascl.net/#1}}}
\providecommand{\doarXiv}[1]{\href{https://arxiv.org/abs/#1}{\nolinkurl{https://arxiv.org/abs/#1}}}

\bibitem[{C. Alcock {et~al.}(2000)Alcock, Allsman, Alves, Axelrod, Becker,
  Bennett, Cook, Dalal, Drake, Freeman, Geha, Griest, Lehner, Marshall,
  Minniti, Nelson, Peterson, Popowski, Pratt, Quinn, Stubbs, Sutherland,
  Tomaney, Vandehei, \& Welch}]{macho}
Alcock, C., Allsman, R.~A., Alves, D.~R., {et~al.} 2000, \bibinfo{title}{{The
  MACHO Project: Microlensing Results from 5.7 Years of Large Magellanic Cloud
  Observations},} The Astrophysical Journal, 542, 281, \dodoi{10.1086/309512}

\bibitem[{C. {Alcock} {et~al.}(2001){Alcock}, {Allsman}, {Alves}, {Axelrod},
  {Becker}, {Bennett}, {Cook}, {Dalal}, {Drake}, {Freeman}, {Geha}, {Griest},
  {Lehner}, {Marshall}, {Minniti}, {Nelson}, {Peterson}, {Popowski}, {Pratt},
  {Quinn}, {Stubbs}, {Sutherland}, {Tomaney}, {Vandehei}, \&
  {Welch}}]{alcock2001}
{Alcock}, C., {Allsman}, R.~A., {Alves}, D.~R., {et~al.} 2001,
  \bibinfo{title}{MACHO Project Limits on Black Hole Dark Matter in the 1--30
  $M_\odot$ Range,} \apjl, 550, L169, \dodoi{10.1086/319636}

\bibitem[{Y. {Ali-Ha{\"\i}moud} {\&} M. {Kamionkowski}(2017){Ali-Ha{\"\i}moud}
  \& {Kamionkowski}}]{alihaimoud2017}
{Ali-Ha{\"\i}moud}, Y., \& {Kamionkowski}, M. 2017, \bibinfo{title}{Cosmic
  microwave background limits on accreting primordial black holes,} \prd, 95,
  043534, \dodoi{10.1103/PhysRevD.95.043534}

\bibitem[{J. {Anderson} {\&} I.~R. {King}(2000){Anderson} \&
  {King}}]{Anderson2000}
{Anderson}, J., \& {King}, I.~R. 2000, \bibinfo{title}{{Toward High-Precision
  Astrometry with WFPC2. I. Deriving an Accurate Point-Spread Function},}
  \pasp, 112, 1360, \dodoi{10.1086/316632}

\bibitem[{D.~C. Bardalez~Gagliuffi {et~al.}(2014)Bardalez~Gagliuffi, Burgasser,
  Gelino, Looper, Nicholls, Schmidt, Cruz, West, Gizis, \& Metchev}]{spex2014}
Bardalez~Gagliuffi, D.~C., Burgasser, A.~J., Gelino, C.~R., {et~al.} 2014,
  \bibinfo{title}{{SpeX SPECTROSCOPY OF UNRESOLVED VERY LOW MASS BINARIES. II.
  IDENTIFICATION OF 14 CANDIDATE BINARIES WITH LATE-M/EARLY-L AND T DWARF
  COMPONENTS},} The Astrophysical Journal, 794, 143,
  \dodoi{10.1088/0004-637x/794/2/143}

\bibitem[{V. Batista {et~al.}(2011)Batista, Gould, Dieters, Dong, Bond,
  Beaulieu, Maoz, Monard, Christie, McCormick, Albrow, Horne, Tsapras,
  {et~al.}}]{batista}
Batista, V., Gould, A., Dieters, S., {et~al.} 2011,
  \bibinfo{title}{{MOA-2009-BLG-387Lb: A massive planet orbiting an M dwarf},}
  Astronomy \& Astrophysics, 529, A102, \dodoi{10.1051/0004-6361/201016111}

\bibitem[{J. Binney {et~al.}(1997)Binney, Gerhard, \& Spergel}]{binney1997}
Binney, J., Gerhard, O., \& Spergel, D. 1997, \bibinfo{title}{{The photometric
  structure of the inner Galaxy},} Monthly Notices of the Royal Astronomical
  Society, 288, 365, \dodoi{10.1093/mnras/288.2.365}

\bibitem[{T.~D. {Brandt}(2016){Brandt}}]{brandt2016}
{Brandt}, T.~D. 2016, \bibinfo{title}{Constraints on MACHO Dark Matter from
  Compact Stellar Systems in Ultra-faint Dwarf Galaxies,} \apjl, 824, L31,
  \dodoi{10.3847/2041-8205/824/2/L31}

\bibitem[{A.~J. Burgasser {\&} {}{the SPLAT Development Team}(2017)Burgasser \&
  {the SPLAT Development Team}}]{splat2017}
Burgasser, A.~J., \& {the SPLAT Development Team}. 2017, \bibinfo{title}{{The
  SpeX Prism Library Analysis Toolkit (SPLAT): A Data Curation Model},}
  Astronomical Society of India Conference Series, 14, 7,
  \dodoi{10.48550/arXiv.1707.00062}

\bibitem[{S. {Calchi Novati} {et~al.}(2015){Calchi Novati}, Gould, Yee,
  Beichman, Bryden, Carey, Fausnaugh, Gaudi, Henderson, Pogge, Shvartzvald,
  Wibking, Zhu, {Spitzer team}, Udalski, Poleski, Pawlak, Szyma{\'n}ski,
  Skowron, Mr{\'o}z, Kozłowski, Wyrzykowski, Pietrukowicz, Pietrzy{\'n}ski,
  Soszy{\'n}ski, Ulaczyk, \& {OGLE group}}]{calchinovati2015}
{Calchi Novati}, S., Gould, A., Yee, J.~C., {et~al.} 2015,
  \bibinfo{title}{{Spitzer IRAC Photometry for Time Series in Crowded Fields},}
  The Astrophysical Journal, 814, 92, \dodoi{10.1088/0004-637x/814/2/92}

\bibitem[{B. Carr {\&} F. K{\"u}hnel(2020)Carr \& K{\"u}hnel}]{carrkuhnel2020}
Carr, B., \& K{\"u}hnel, F. 2020, \bibinfo{title}{{Primordial Black Holes as
  Dark Matter: Recent Developments},} Annual Review of Nuclear and Particle
  Science, 70, 355, \dodoi{10.1146/annurev-nucl-050520-125911}

\bibitem[{B.~J. Carr(1975)Carr}]{Carr1975PBHMassSpectrum}
Carr, B.~J. 1975, \bibinfo{title}{The Primordial Black Hole Mass Spectrum,} The
  Astrophysical Journal, 201, 1, \dodoi{10.1086/153853}

\bibitem[{B.~J. {Carr} {et~al.}(2010){Carr}, {Kohri}, {Sendouda}, \&
  {Yokoyama}}]{carr2010}
{Carr}, B.~J., {Kohri}, K., {Sendouda}, Y., \& {Yokoyama}, J. 2010,
  \bibinfo{title}{New cosmological constraints on primordial black holes,}
  \prd, 81, 104019, \dodoi{10.1103/PhysRevD.81.104019}

\bibitem[{F. {Castelli} {\&} R.~L. {Kurucz}(2003){Castelli} \&
  {Kurucz}}]{Castelli2003}
{Castelli}, F., \& {Kurucz}, R.~L. 2003, \bibinfo{title}{{New Grids of ATLAS9
  Model Atmospheres},} in IAU Symposium, Vol. 210, Modelling of Stellar
  Atmospheres, ed. N.~{Piskunov}, W.~W. {Weiss}, \& D.~F. {Gray}, A20,
  \dodoi{10.48550/arXiv.astro-ph/0405087}

\bibitem[{D. Croon {et~al.}(2020)Croon, McKeen, Raj, \& Wang}]{Croon2020}
Croon, D., McKeen, D., Raj, N., \& Wang, Z. 2020, \bibinfo{title}{{Subaru-HSC}
  through a different lens: Microlensing by extended dark matter structures,}
  Physical Review D, 102, 083021, \dodoi{10.1103/PhysRevD.102.083021}

\bibitem[{W. DeRocco {et~al.}(2024{\natexlab{a}})DeRocco, Frangipane, Hamer,
  Profumo, \& Smyth}]{deroccoroman}
DeRocco, W., Frangipane, E., Hamer, N., Profumo, S., \& Smyth, N.
  2024{\natexlab{a}}, \bibinfo{title}{Revealing terrestrial-mass primordial
  black holes with the Nancy Grace Roman Space Telescope,} \prd, 109, 023013,
  \dodoi{10.1103/PhysRevD.109.023013}

\bibitem[{W. DeRocco {et~al.}(2024{\natexlab{b}})DeRocco, Smyth, \&
  Profumo}]{derocco2024}
DeRocco, W., Smyth, N., \& Profumo, S. 2024{\natexlab{b}},
  \bibinfo{title}{{Constraints on sub-terrestrial free-floating planets from
  Subaru microlensing observations},} Monthly Notices of the Royal Astronomical
  Society, 527, 8921, \dodoi{10.1093/mnras/stad3824}

\bibitem[{J.~K. Faherty {et~al.}(2016)Faherty, Riedel, Cruz, Gagne, Filippazzo,
  Lambrides, Fica, Weinberger, Thorstensen, Tinney, Baldassare, Lemonier, \&
  Rice}]{faherty}
Faherty, J.~K., Riedel, A.~R., Cruz, K.~L., {et~al.} 2016,
  \bibinfo{title}{{POPULATION PROPERTIES OF BROWN DWARF ANALOGS TO
  EXOPLANETS},} The Astrophysical Journal Supplement Series, 225, 10,
  \dodoi{10.3847/0067-0049/225/1/10}

\bibitem[{J.~C. Filippazzo {et~al.}(2015)Filippazzo, Rice, Faherty, Cruz,
  Van~Gordon, \& Looper}]{filippazzo}
Filippazzo, J.~C., Rice, E.~L., Faherty, J., {et~al.} 2015,
  \bibinfo{title}{{FUNDAMENTAL PARAMETERS AND SPECTRAL ENERGY DISTRIBUTIONS OF
  YOUNG AND FIELD AGE OBJECTS WITH MASSES SPANNING THE STELLAR TO PLANETARY
  REGIME},} The Astrophysical Journal, 810, 158,
  \dodoi{10.1088/0004-637x/810/2/158}

\bibitem[{K. {Griest} {et~al.}(2014){Griest}, {Cieplak}, \&
  {Lehner}}]{griest2014}
{Griest}, K., {Cieplak}, A.~M., \& {Lehner}, M.~J. 2014,
  \bibinfo{title}{Experimental Limits on Primordial Black Hole Dark Matter from
  the First 2 yr of Kepler Data,} \apj, 786, 158,
  \dodoi{10.1088/0004-637X/786/2/158}

\bibitem[{K. Griest {et~al.}(1991)Griest, Alcock, Axelrod, Bennett, Cook,
  Freeman, Park, Perlmutter, Peterson, Quinn, Rodgers, \&
  Stubbs}]{Griest1991MicrolensingLimits}
Griest, K., Alcock, C., Axelrod, T.~S., {et~al.} 1991,
  \bibinfo{title}{Gravitational Microlensing as a Method of Detecting Disk Dark
  Matter and Faint Disk Stars,} The Astrophysical Journal Letters, 372, L79,
  \dodoi{10.1086/186028}

\bibitem[{S.~W. Hawking(1974)Hawking}]{Hawking1974BlackHoleExplosions}
Hawking, S.~W. 1974, \bibinfo{title}{Black hole explosions?} Nature, 248, 30,
  \dodoi{10.1038/248030a0}

\bibitem[{J.~A. Holtzman {et~al.}(2008)Holtzman, Marriner, Kessler, Sako,
  Dilday, Frieman, Schneider, Bassett, Becker, Cinabro, DeJongh, Depoy, Doi,
  Garnavich, Hogan, Jha, Konishi, Lampeitl, Marshall, McGinnis, Miknaitis,
  Nichol, Prieto, Riess, Richmond, Romani, Smith, Takanashi, Tokita, van~der
  Heyden, Yasuda, \& Zheng}]{holtzman2008}
Holtzman, J.~A., Marriner, J., Kessler, R., {et~al.} 2008, \bibinfo{title}{{The
  Sloan Digital Sky Survey-II: Photometry and Supernova Ia Light Curves from
  the 2005 Data},} The Astronomical Journal, 136, 2306,
  \dodoi{10.1088/0004-6256/136/6/2306}

\bibitem[{P.~J. Huber(1964)Huber}]{huber1964robust}
Huber, P.~J. 1964, \bibinfo{title}{Robust Estimation of a Location Parameter,}
  The Annals of Mathematical Statistics, 35, 73,
  \dodoi{10.1214/aoms/1177703732}

\bibitem[{N. Kallivayalil {et~al.}(2013)Kallivayalil, van~der Marel, Besla,
  Anderson, \& Alcock}]{kallivayalil}
Kallivayalil, N., van~der Marel, R.~P., Besla, G., Anderson, J., \& Alcock, C.
  2013, \bibinfo{title}{{THIRD-EPOCH MAGELLANIC CLOUD PROPER MOTIONS. I. HUBBLE
  SPACE TELESCOPE/WFC3 DATA AND ORBIT IMPLICATIONS},} The Astrophysical
  Journal, 764, 161, \dodoi{10.1088/0004-637x/764/2/161}

\bibitem[{B.~J. Kavanagh(2019)Kavanagh}]{pbhbounds}
Kavanagh, B.~J. 2019, {bradkav/PBHbounds: Release version}, Zenodo
  \dodoi{10.5281/zenodo.3538999}

\bibitem[{D.-W. Kim {et~al.}(2014)Kim, Protopapas, Bailer-Jones, Byun, Chang,
  Marquette, \& Shin}]{kim}
Kim, D.-W., Protopapas, P., Bailer-Jones, C. A.~L., {et~al.} 2014,
  \bibinfo{title}{{The EPOCH Project. I. Periodic variable stars in the EROS-2
  LMC database},} Astronomy \& Astrophysics, 566, A43,
  \dodoi{10.1051/0004-6361/201323252}

\bibitem[{R.~A. Knop {et~al.}(2003)Knop, Aldering, Amanullah, Astier, Blanc,
  Burns, Conley, Deustua, Doi, Ellis, Fabbro, Folatelli, Fruchter, Garavini,
  Garmond, Garton, Gibbons, Goldhaber, Goobar, Groom, Hardin, Hook, Howell,
  Kim, Lee, Lidman, Mendez, Nobili, Nugent, Pain, Panagia, Pennypacker,
  Perlmutter, Quimby, Raux, Regnault, Ruiz-Lapuente, Sainton, Schaefer,
  Schahmaneche, Smith, Spadafora, Stanishev, Sullivan, Walton, Wang,
  Wood-Vasey, Yasuda, \& {The Supernova Cosmology Project}}]{knop2003}
Knop, R.~A., Aldering, G., Amanullah, R., {et~al.} 2003, \bibinfo{title}{{New
  Constraints on $\Omega_M$, $\Omega_\Lambda$, and $w$ from an Independent Set
  of 11 High-Redshift Supernovae Observed with the Hubble Space Telescope},}
  The Astrophysical Journal, 598, 102, \dodoi{10.1086/378560}

\bibitem[{B.~V. Lehmann {et~al.}(2018)Lehmann, Profumo, \& Yant}]{lehmann2018}
Lehmann, B.~V., Profumo, S., \& Yant, J. 2018, \bibinfo{title}{{The
  maximal-density mass function for primordial black hole dark matter},} \jcap,
  2018, 007, \dodoi{10.1088/1475-7516/2018/04/007}

\bibitem[{J. {Manshanden} {et~al.}(2019){Manshanden}, {Gaggero}, {Bertone},
  {Connors}, \& {Ricotti}}]{manshanden2019}
{Manshanden}, J., {Gaggero}, D., {Bertone}, G., {Connors}, R. M.~T., \&
  {Ricotti}, M. 2019, \bibinfo{title}{Multi-wavelength astronomical searches
  for primordial black holes,} \jcap, 2019, 026,
  \dodoi{10.1088/1475-7516/2019/06/026}

\bibitem[{P.~J. McMillan(2017)McMillan}]{mcmillan}
McMillan, P.~J. 2017, \bibinfo{title}{{The mass distribution and gravitational
  potential of the Milky Way},} Monthly Notices of the Royal Astronomical
  Society, 465, 76, \dodoi{10.1093/mnras/stw2759}

\bibitem[{P. Mr{\'o}z {\&} A. Udalski(2026)Mr{\'o}z \& Udalski}]{mrozHSC}
Mr{\'o}z, P., \& Udalski, A. 2026, \bibinfo{title}{{Eppur non si trovano Vol.
  2: No Planetary-Mass Primordial Black Holes toward the Andromeda Galaxy},}
  Acta Astronomica, 76, 1, \dodoi{10.32023/0001-5237/76.1.1}

\bibitem[{P. Mr{\'o}z {et~al.}(2024{\natexlab{a}})Mr{\'o}z, Udalski,
  Szyma{\'n}ski, Kapusta, Soszy{\'n}ski, Wyrzykowski, Pietrukowicz,
  Koz{\l}owski, Poleski, Skowron, Skowron, Ulaczyk, Gromadzki, Rybicki, Iwanek,
  Wrona, \& Ratajczak}]{ogle}
Mr{\'o}z, P., Udalski, A., Szyma{\'n}ski, M.~K., {et~al.} 2024{\natexlab{a}},
  \bibinfo{title}{{Microlensing Optical Depth and Event Rate toward the Large
  Magellanic Cloud Based on 20 yr of OGLE Observations},} The Astrophysical
  Journal Supplement Series, 273, 4, \dodoi{10.3847/1538-4365/ad452e}

\bibitem[{P. Mr{\'o}z {et~al.}(2024{\natexlab{b}})Mr{\'o}z, Udalski,
  Szyma{\'n}ski, Soszy{\'n}ski, Pietrukowicz, Koz{\l}owski, Poleski, Skowron,
  Ulaczyk, Gromadzki, Rybicki, Iwanek, Wrona, \& Mr{\'o}z}]{shortogle}
Mr{\'o}z, P., Udalski, A., Szyma{\'n}ski, M.~K., {et~al.} 2024{\natexlab{b}},
  \bibinfo{title}{{Limits on Planetary-mass Primordial Black Holes from the
  OGLE High-cadence Survey of the Magellanic Clouds},} The Astrophysical
  Journal Letters, 976, L19, \dodoi{10.3847/2041-8213/ad8e68}

\bibitem[{J.~F. Navarro {et~al.}(1997)Navarro, Frenk, \& White}]{nfw}
Navarro, J.~F., Frenk, C.~S., \& White, S. D.~M. 1997, \bibinfo{title}{{A
  Universal Density Profile from Hierarchical Clustering},} The Astrophysical
  Journal, 490, 493, \dodoi{10.1086/304888}

\bibitem[{H.~R. {Neilson} {\&} J.~B. {Lester}(2011){Neilson} \&
  {Lester}}]{Neilson2011}
{Neilson}, H.~R., \& {Lester}, J.~B. 2011, \bibinfo{title}{{Limb darkening in
  spherical stellar atmospheres},} \aap, 530, A65,
  \dodoi{10.1051/0004-6361/201116623}

\bibitem[{H. Niikura {et~al.}(2019{\natexlab{a}})Niikura, Takada, Yokoyama,
  Sumi, \& Masaki}]{niikuraogle}
Niikura, H., Takada, M., Yokoyama, S., Sumi, T., \& Masaki, S.
  2019{\natexlab{a}}, \bibinfo{title}{{Constraints on Earth-mass primordial
  black holes from OGLE 5-year microlensing events},} Physical Review D, 99,
  083503, \dodoi{10.1103/PhysRevD.99.083503}

\bibitem[{H. Niikura {et~al.}(2019{\natexlab{b}})Niikura, Takada, Yasuda,
  Lupton, Sumi, More, Kurita, Sugiyama, More, Oguri, \& Chiba}]{niikura2019}
Niikura, H., Takada, M., Yasuda, N., {et~al.} 2019{\natexlab{b}},
  \bibinfo{title}{{Microlensing constraints on primordial black holes with
  Subaru/HSC Andromeda observations},} Nature Astronomy, 3, 524,
  \dodoi{10.1038/s41550-019-0723-1}

\bibitem[{B. Paczy{\'n}ski(1986)Paczy{\'n}ski}]{paczynski}
Paczy{\'n}ski, B. 1986, \bibinfo{title}{{Gravitational Microlensing by the
  Galactic Halo},} The Astrophysical Journal, 304, 1, \dodoi{10.1086/164140}

\bibitem[{G. Pietrzy{\'n}ski {et~al.}(2019)Pietrzy{\'n}ski, Graczyk, Gallenne,
  Gieren, Thompson, Pilecki, Karczmarek, G{\'o}rski, Suchomska, Taormina,
  Zgirski, Wielg{\'o}rski, Ko{\l}aczkowski, Konorski, Villanova, Nardetto,
  Kervella, Bresolin, Kudritzki, Storm, Smolec, \& Narloch}]{distance}
Pietrzy{\'n}ski, G., Graczyk, D., Gallenne, A., {et~al.} 2019,
  \bibinfo{title}{{A distance to the Large Magellanic Cloud that is precise to
  one per cent},} Nature, 567, 200, \dodoi{10.1038/s41586-019-0999-4}

\bibitem[{M. {Pitkin} {et~al.}(2014){Pitkin}, {Williams}, {Fletcher}, \&
  {Grant}}]{pitkin2014}
{Pitkin}, M., {Williams}, D., {Fletcher}, L., \& {Grant}, S.~D.~T. 2014,
  \bibinfo{title}{A {Bayesian} method for detecting stellar flares,} \mnras,
  445, 2268, \dodoi{10.1093/mnras/stu1889}

\bibitem[{{}{@pmcao} {et~al.}(2026){@pmcao}, Cao, \& Cao}]{cao}
{@pmcao}, Cao, A., \& Cao, A. 2026, {16,978 uncatalogued periodic variable star
  candidates toward the LMC from one night of Roman F146 imaging}, SkyDex
  online research report and candidate catalogue
  \url{https://skydex.org/roman-lmc-short-period-variable-candidates}

\bibitem[{D. Saumon {\&} M.~S. Marley(2008)Saumon \& Marley}]{sm08}
Saumon, D., \& Marley, M.~S. 2008, \bibinfo{title}{{The Evolution of L and T
  Dwarfs in Color-Magnitude Diagrams},} The Astrophysical Journal, 689, 1327,
  \dodoi{10.1086/592734}

\bibitem[{R. Sch{\"o}nrich {et~al.}(2010)Sch{\"o}nrich, Binney, \&
  Dehnen}]{solar}
Sch{\"o}nrich, R., Binney, J., \& Dehnen, W. 2010, \bibinfo{title}{{Local
  kinematics and the local standard of rest},} Monthly Notices of the Royal
  Astronomical Society, 403, 1829, \dodoi{10.1111/j.1365-2966.2010.16253.x}

\bibitem[{N. {Smyth} {et~al.}(2020){Smyth}, {Profumo}, {English}, {Jeltema},
  {McKinnon}, \& {Guhathakurta}}]{Smyth2020}
{Smyth}, N., {Profumo}, S., {English}, S., {et~al.} 2020,
  \bibinfo{title}{{Updated constraints on asteroid-mass primordial black holes
  as dark matter},} Physical Review D, 101, 063005,
  \dodoi{10.1103/PhysRevD.101.063005}

\bibitem[{I. Soszy{\'n}ski {et~al.}(2009)Soszy{\'n}ski, Udalski, Szyma{\'n}ski,
  Kubiak, Pietrzy{\'n}ski, Wyrzykowski, Szewczyk, Ulaczyk, \&
  Poleski}]{ogle3lpv}
Soszy{\'n}ski, I., Udalski, A., Szyma{\'n}ski, M.~K., {et~al.} 2009,
  \bibinfo{title}{{The Optical Gravitational Lensing Experiment. The OGLE-III
  Catalog of Variable Stars. IV. Long-Period Variables in the Large Magellanic
  Cloud},} Acta Astronomica, 59, 239.
\newblock \doarXiv{0910.1354}

\bibitem[{S. Sugiyama {et~al.}(2026)Sugiyama, Takada, Yasuda, \&
  Tominaga}]{sugiyama2026}
Sugiyama, S., Takada, M., Yasuda, N., \& Tominaga, N. 2026,
  \bibinfo{title}{{Microlensing constraints on Primordial Black Hole abundance
  with Subaru Hyper Suprime-Cam observations of Andromeda},} arXiv e-prints,
  arXiv:2602.05840, \dodoi{10.48550/arXiv.2602.05840}

\bibitem[{M. Tewes {et~al.}(2013)Tewes, Courbin, Meylan, Kochanek, Eulaers,
  Cantale, Mosquera, Magain, Van~Winckel, Sluse, Cataldi, V{\"o}r{\"o}s, \&
  Dye}]{tewes2013}
Tewes, M., Courbin, F., Meylan, G., {et~al.} 2013, \bibinfo{title}{{COSMOGRAIL:
  the COSmological MOnitoring of GRAvItational Lenses. XIII. Time delays and
  9-yr optical monitoring of the lensed quasar RX J1131$-$1231},} Astronomy
  \&amp; Astrophysics, 556, A22, \dodoi{10.1051/0004-6361/201220352}

\bibitem[{P. Tisserand {et~al.}(2007)Tisserand, Le~Guillou, Afonso, Albert,
  Andersen, Ansari, Aubourg, Bareyre, Beaulieu, Charlot, Coutures, Ferlet,
  Fouqu{\'e}, Glicenstein, Goldman, Gould, Graff, Gros, Haissinski, Hamadache,
  de~Kat, Lasserre, Lesquoy, Loup, Magneville, Marquette, Maurice, Maury,
  Milsztajn, Moniez, Palanque-Delabrouille, Perdereau, Rahal, Rich, Spiro,
  Vidal-Madjar, Vigroux, \& {S. Zylberajch (The EROS-2
  collaboration)}}]{tisserand}
Tisserand, P., Le~Guillou, L., Afonso, C., {et~al.} 2007,
  \bibinfo{title}{{Limits on the Macho content of the Galactic Halo from the
  EROS-2 Survey of the Magellanic Clouds},} Astronomy \& Astrophysics, 469,
  387, \dodoi{10.1051/0004-6361:20066017}

\end{thebibliography}
\end{document}